\documentclass[aps,twocolumn,floatfix,10pt,
superscriptaddress,amsmath,amssymb]{revtex4-2}
\usepackage[T1]{fontenc}
\usepackage{lmodern}
\usepackage{amsmath,amssymb,xcolor,amsthm,bm,mathtools,mathrsfs,physics}
\usepackage{graphicx,booktabs,array}
\usepackage{tikz,pgfplots}
\usetikzlibrary{arrows.meta}
\pgfplotsset{compat=1.17}
\usepackage{xurl}
\usepackage[hidelinks]{hyperref}
\newcommand{\ii}{\mathrm i}
\newcommand{\ee}{\mathrm e}

\newcommand{\cO}{\mathcal O}

\newcommand{\cN}{\mathcal N}
\newcommand{\cU}{\mathcal U}

\newcommand{\CK}{\mathcal C_K}

\newcommand{\KG}{\mathrm{KG}}
\DeclareMathOperator{\arsinh}{arsinh}

\numberwithin{equation}{section}

\begin{document}

\raggedbottom

\title{Scalar and Spinor Realizations of Conformal 
Krylov Dynamics in AdS$_2$}

\author{Mohsen Alishahiha}
\email{alishah@ipm.ir}
\affiliation{School of Quantum Physics and Matter, Institute for Research in Fundamental Sciences (IPM), P.O. Box 19395-5531, Tehran, Iran}

\author{Souvik Banerjee}
\email{souvik.banerjee@christuniversity.in}
\affiliation{Department of Physics and Electronics, Christ University, Bengaluru 560029, India}

\begin{abstract}
A free scalar and a free neutral spinor on fixed AdS$_2$ have different responses, yet once each is converted to its thermal midpoint form, we show, both give exactly the same normalized spectral measure. This fixes the same Krylov chain for the two fields at every common conformal weight. We then build explicit unitary maps from the operator Krylov space to the abstract chain and from the chain to the global bulk modes. Under these maps, Krylov evolution becomes an AdS$_2$ boost and Krylov depth becomes the excess global energy, giving a complete operator--chain--bulk realization for both fields within the free-probe setting. The shared chain does not, however, fix where the excitation sits. On a common global-time slice the spinor has heavier tails and larger radial quantiles, and at the Breitenlohner--Freedman/massless point its mean radius diverges while the scalar's stays finite. The Noether charge that governs complexity growth reinforces this: its integrated value is the same for both fields, but its local profile reverses the norm ordering, and the spinor's charge-weighted mean radius remains finite at every weight. Shared Krylov dynamics, and even shared complexity growth, leave bulk localization undetermined.
\end{abstract}

\maketitle

\section{Introduction}
\label{sec:introduction}

Krylov methods recast state or operator evolution as a tridiagonal
Jacobi problem on the cyclic subspace generated by a chosen seed and
dynamical generator. The Lanczos coefficients depend on the seed,
generator, and inner product; when the associated moment problem is
determinate, they are uniquely fixed by the corresponding spectral
measure~\cite{Lanczos:1950zz,ViswanathMuller,Teschl,Muck:2022xfc}.
In operator Krylov space, this construction describes the spreading
of an operator over an orthonormal basis, while operator Krylov
complexity measures its mean depth along the
chain~\cite{Parker:2018yvk,Barbon:2019wsy}. For reviews of Krylov
methods and their applications to quantum dynamics, see
Refs.~\cite{Nandy:2024evd,Rabinovici:2025otw,Jeong:2026gdc}.

A particularly tractable example arises when the seed correlator has
conformal thermal dynamics. With the symmetric midpoint thermal inner
product, the Lanczos problem is organized by a positive lowest-weight
representation of $\mathfrak{sl}(2,\mathbb R)$. This structure gives
exact Lanczos coefficients and closed-form evolution amplitudes; the
occupation probabilities follow a negative-binomial n
fixed by the conformal
weight~\cite{Dymarsky:2021bjq,Caputa:2021,Caputa:2021sib}.

In holography, constructions of bulk Hilbert spaces in double-scaled
Sachdev--Ye--Kitaev models and their relation to
Jackiw--Teitelboim gravity have motivated connections between Krylov
observables and wormhole
length~\cite{Lin:2022rbf,Rabinovici:2023yex,Heller:2024ldz,Ambrosini:2024sre,Fu:2025kkh}.
Other proposals relate the growth rate of spread complexity to bulk
radial momentum~\cite{Caputa:2024sux,He:2024pox,
Aguilar-Gutierrez:2025kmw,BitaghsirFadafan:2026lek,
Nunez:2026vhw,Chatzis:2026oou,Fatemiabhari:2026eem,Qian:2026xjq,
Conti:2026dsx},
or interpret complexity in terms of energy measured by a bulk
observer~\cite{Li:2025fqz,Li:2026pdh}. Since these proposals involve
different states, generators, and gravitational settings, a
geometric interpretation in one setting need not extend to another.
It is therefore important to determine which bulk properties are
fixed by the Krylov chain and which depend on the bulk field that
realizes it.

Several works have established important connections between Krylov
dynamics and bulk matter. Discrete scattering methods relate Krylov
resonances to black-hole response~\cite{Dodelson:2025rng}, while
near-horizon analyses identify the conformal chain with a scalar
lowest-weight representation and its Liouvillian with an AdS$_2$
boost, yielding an exact $SL(2,\mathbb R)$ dictionary
~\cite{Jeong:2026iac}. More generally, the conformal Krylov data at
arbitrary weight can be recovered from the boundary limit of a
normalized two-sided scalar propagator in Rindler-AdS$_{d+1}$
~\cite{Aguilar-Gutierrez:2025kmw}. In the context of cumulative
occupation probabilities~\cite{Chowdhury:2026fjb,Alishahiha:2026sav},
the BF-bound scalar analysis matched the symmetric-midpoint thermal
spectral measure to the conformal-chain measure and derived the
finite-mass source--response ratio~\cite{Alishahiha:2026bux}. These
results provide essential scalar and representation-theoretic
foundations for the present construction. Complementary studies have
characterized the invariant solution spaces of scalar and Dirac fields
in AdS$_2$, including their self-adjoint boundary conditions and
lowest-weight representations~\cite{Higuchi:2021fxg,Blanco:2022quy}.
Finally, scalar spread complexity has been related to the excess
global energy generated by boost evolution
~\cite{Li:2026pdh,Jeong:2026iac}.

The question we address is whether distinct bulk matter fields can
realize the same complete Krylov chain, and, if so, which of their
bulk observables must agree. We construct a paired realization using
a free scalar and a neutral spinor on fixed AdS$_2$. For every common
admissible representation weight $k>0$, their ingoing thermal
responses yield the same positive, normalized spectral measure after
the appropriate bosonic or fermionic midpoint
Kubo--Martin--Schwinger (KMS) conversion. The underlying retarded
spectral functions are different; it is the distinct thermal factors
for bosons and fermions that make the normalized midpoint measures
coincide.

The common measure fixes the complete Jacobi problem. The diagonal
Lanczos coefficients vanish, $a_n=0$, and the off-diagonal
coefficients are
\begin{equation}
   b_n=\alpha\sqrt{n(n+2k-1)},\qquad \alpha=\pi T .
\end{equation}
Thus, at matched weight, the scalar and spinor have identical
Krylov amplitudes, occupation probabilities, and observables
determined solely by the chain.

We next construct normalized global scalar and spinor modes and
unitary maps between their one-particle spaces and the abstract
Krylov chain. Under these maps, the chain generator becomes the
AdS$_2$ boost generator, while the Krylov number operator becomes
the dimensionless global energy above the lowest-weight mode.
Consequently, a chain state defines a bulk wavepacket with the same
expansion coefficients and the appropriate physical inner product.
Together with the thermal operator construction, these maps give an
exact operator--chain--bulk correspondence within the specified
cyclic operator spaces and one-particle sectors on the fixed
background. The common asymptotic Lanczos slope does not determine
the bulk matter content: the same exactly linear chain admits both a
BF-bound scalar and a massless spinor realization.

Although the two wavepackets have identical Krylov amplitudes, their
spatial norm densities are different. We derive the corresponding
profiles and show that their algebraic tails and moment-convergence
thresholds depend on the field. At large complexity, fixed radial
quantiles approach the horizon with the same inverse-square scaling
in $\mathcal C_K+k$, but with field-dependent coefficients. Mean
radial offsets are more sensitive to the tails and can have
different convergence properties. The Krylov chain therefore fixes
the global energy-space distribution, but not the local spatial
profile of the bulk wavepacket.

We also compare the local Noether-charge densities whose integrals
determine the complexity growth rate. The integrated charge is
the same for the scalar and spinor, but their normalized spatial
charge profiles exhibit the opposite concentration ordering to
their norm profiles: every central interval contains a larger
fraction of spinor charge but a smaller fraction of spinor norm.
Moreover, the spinor charge-weighted mean radius is finite for every
$k>0$ and has an inverse-square radial offset at large complexity.
This remains true at the massless point, where the spinor
norm-weighted mean radius diverges. These results show that even
when the complete Krylov evolution and integrated Noether charge
agree, local bulk distributions can retain detailed information
about the matter realization.

The common Lanczos slope $\alpha=\pi T$ should not be interpreted
as evidence for microscopic many-body chaos
\cite{Parker:2018yvk,Nandy:2024evd}: both realizations considered
here are free probes with prescribed conformal dynamics. Rather,
our results separate the spectral and representation-theoretic data
shared by the two fields from the field-dependent information
needed to determine their bulk localization.

The paper is organized as follows.
Section~\ref{sec:thermal} derives the common midpoint measure and
the exact conformal chain from the scalar and spinor responses.
Section~\ref{sec:global} constructs the normalized bulk modes and
their unitary correspondence with the chain.
Section~\ref{sec:spatial} compares the spatial norm profiles, radial
quantiles, and mean localization.
Section~\ref{sec:momentum} identifies the common integrated Noether
charge, establishes the reversed concentration ordering of its
local profiles, and derives the charge-weighted radial means.
Section~\ref{sec:discussion} discusses the implications and scope
of the correspondence.
Appendices~\ref{app:bulkresponses}--\ref{app:globalmodes} provide
the response, spectral, and boundary-condition details, while
Appendix~\ref{app:momentum} gives the stress-tensor derivations,
boundary completion, and charge-moment estimates.


\section{Exact thermal matter--Krylov correspondence}
\label{sec:thermal}

In this section, we show that a free scalar and a free neutral spinor on the same fixed thermal AdS$_2$ background realize an identical conformal Krylov chain, despite their different masses, spins, and physical responses. The key is their common normalized symmetric thermal measure, which reduces in both cases to the same $\rho_k(\omega)$, the spectral density of the $SL(2,\mathbb{R})$ Jacobi operator at representation weight $k$. This equivalence goes beyond matching asymptotic growth rates or a few relaxation poles: it fixes the full frequency dependence, including normalization, for two distinct bulk fields within a single abstract chain.

\subsection{Setup and the common midpoint measure}
\label{sec:thermal:setup}

We work on the universal cover of AdS$_2$, using the thermal exterior coordinates
\begin{align}
& d s^2=-f(r) d t_B^2+\frac{ d r^2}{f(r)},
\qquad
f(r)=\frac{r^2-r_h^2}{\ell^2},
\nonumber\\
&\alpha=\frac{r_h}{2\ell^2}=\pi T,
\qquad
\beta=\frac{\pi}{\alpha}.
\label{eq:geometry}
\end{align}
We take $T>0$ and work in the Hartle--Hawking state, with both probe fields treated as free fields on the same fixed background. The probes are a scalar of mass $m_{\mathrm S}$ and a neutral spinor of mass $m_{\mathrm F}$, whose masses are related to a common representation weight $k>0$ by
\begin{equation}
m_{\mathrm S}^2\ell^2=k(k-1),
\qquad
m_{\mathrm F}^2\ell^2=\left(k-\tfrac12\right)^2.
\label{eq:massrelations}
\end{equation}
The relations \eqref{eq:massrelations} express the scalar and spinor mass--dimension relations in AdS$_2$. By choosing the masses in this way, we parameterize the two probes by the same quantity $k$, which serves as their common $SL(2,\mathbb{R})$ lowest-weight label. The scalar and spinor therefore share the same representation parameter, although their bulk masses, spins, and boundary conditions need not coincide.

For the scalar, the two possible boundary dimensions are $k$ and $1-k$. The standard branch corresponds to $k\geq\tfrac12$, while the positive-weight alternate branch is available for $0<k<\tfrac12$. At $k=\tfrac12$, the two scalar dimensions coincide and the near-boundary expansion develops a logarithmic term; this is the scalar Breitenlohner--Freedman (BF) threshold. For the spinor, the corresponding value $k=\tfrac12$ gives a massless bulk field, but does not produce an analogous logarithmic source.

We consider a Hermitian scalar operator $\mathcal O=\mathcal O^\dagger$ and choose $F=F^\dagger$, a Hermitian component of a neutral fermionic operator in a charge-conjugation-symmetric channel. Their retarded response functions are
\begin{align}
\chi_{k,S}^R(t_B)&=- i\theta(t_B)
\langle[\cO(t_B),\cO(0)]\rangle_\beta,
\label{eq:retardedscalar}\\[2pt]
\chi_{k,F}^R(t_B)&=- i\theta(t_B)
\langle\{F(t_B),F(0)\}\rangle_\beta,
\label{eq:retardedfermion}
\end{align}
where the commutator and anticommutator implement the respective bosonic and fermionic operator algebras. Let $H$ denote the
Hamiltonian generating translations in the thermal time $t_B$.
Thermal expectation values are defined by
\begin{equation}
\langle A\rangle_\beta
=\frac{1}{Z_\beta}\Tr\left(\ee^{-\beta H}A\right),
\qquad Z_\beta=\Tr\ee^{-\beta H},
\label{eq:thermalexpectation}
\end{equation}
with $\beta=1/T$ being the inverse temperature.

We adopt the Fourier convention
\begin{equation}
R(z)=\int \ee^{ i zt_B}R(t_B)\, d t_B
\label{eq:fourierretarded}
\end{equation}
for retarded functions, so that $R(z)$ is analytic for $\Im z>0$. To relate the retarded responses to thermal transition data, we introduce the greater and lesser Wightman spectra :
\begin{align}
W^>(\omega)&=\frac{1}{2\pi}\int \ee^{ i\omega t_B}
\langle A(t_B)B(0)\rangle_\beta\, d t_B,
\nonumber\\
W^<(\omega)&=\frac{1}{2\pi}\int \ee^{ i\omega t_B}
\langle B(0)A(t_B)\rangle_\beta\, d t_B.
\label{eq:Wightman}
\end{align}
Here $(A,B)=(\cO,\cO)$ for the scalar and
$(A,B)=(F,F^\dagger)=(F,F)$ for the Majorana spinor.
Their greater Wightman functions admit the following Lehmann representations for $s\in\{\mathrm S,\mathrm F\}$:
\begin{equation}
 W_s^>(\omega)=\frac{1}{Z_\beta}
 \sum_{a,b}e^{-\beta E_b}
 \left|(\mathcal O_s)_{ab}\right|^2
 \delta(\omega-E_a+E_b),
 \label{eq:wightmanlehmann}
\end{equation}
where $\mathcal O_{\mathrm S}=\cO$ and
$\mathcal O_{\mathrm F}=F$. The corresponding lesser
spectra follow from the KMS relation. These representations
make the non-negativity of both Wightman spectra manifest.

The imaginary part of a retarded correlator extracts the Fourier transform of the corresponding commutator or anticommutator. Accordingly, the absorptive spectral densities
\begin{align}
	\rho_{\mathrm S}(\omega)&=-\frac1\pi\Im\chi_{k,S}^R(\omega+ i0),
	\nonumber\\
	\rho_{\mathrm F}(\omega)&=-\frac1\pi\Im \chi_{k,F}^R(\omega+ i0),
	\label{eq:bulkcomm}
\end{align}
are related to the Wightman spectra by
\begin{align}
\rho_S(\omega)&=W_S^>(\omega)-W_S^<(\omega),\nonumber\\
\rho_F(\omega)&=W_F^>(\omega)+W_F^<(\omega).
\end{align}
The relative sign follows from the commutator in the scalar response and the anticommutator in the fermionic response. Solving the bulk wave equations with ingoing boundary conditions at the horizon, and extracting the corresponding boundary responses, we obtain the absorptive spectral densities~\cite{Son:2002sd,Faulkner:2009wj} 
\begin{align}
	\rho_{\mathrm S}(\omega)&
	=D_{\mathrm S}\sinh(\pi\Omega)|\Gamma(k+ i\Omega)|^2,
	\nonumber\\
	\rho_{\mathrm F}(\omega)&
	=D_{\mathrm F}\cosh(\pi\Omega)|\Gamma(k+ i\Omega)|^2,
	\label{eq:bulkcomm1}
\end{align}
where $\Omega=\omega/(2\alpha)$. The positive constants $D_{\mathrm S}$ and $D_{\mathrm F}$ depend on the boundary-source normalization and quantization; their derivation is given in Appendix~\ref{app:bulkresponses}. The scalar spectral density is odd in frequency, whereas the fermionic one is even. In particular, the scalar absorptive spectral density is not itself a positive measure on the full frequency axis.

The Kubo–Martin–Schwinger (KMS) relation, which in the frequency space takes the form $W^>(\omega)=\ee^{\beta\omega}W^<(\omega)$, however, allows us to construct positive, frequency-symmetric midpoint measures for the scalar and fermionic channels, respectively
\begin{equation}
	\widetilde\rho_{\mathrm W}^{\mathrm S}(\omega)
	=\frac{\rho_{\mathrm S}(\omega)}{2\sinh(\beta\omega/2)},
	\qquad
	\widetilde\rho_{\mathrm W}^{\mathrm F}(\omega)
	=\frac{\rho_{\mathrm F}(\omega)}{2\cosh(\beta\omega/2)}.
	\label{eq:KMSconversion}
\end{equation}

These midpoint-weighted spectra can equivalently be written in terms of the greater Wightman functions as
\begin{equation}
	\widetilde\rho_W^s(\omega)
	=e^{-\beta\omega/2}W_s^>(\omega),
	\qquad s\in\{\mathrm S,\mathrm F\}.
	\label{eq:midpointwightman}
\end{equation}
From \eqref{eq:wightmanlehmann} their Lehmann representation can be written as
\begin{equation}
	\widetilde\rho_W^s(\omega)
	=
	\frac{1}{Z_\beta}
	\sum_{a,b}
	e^{-\beta(E_a+E_b)/2}
	\left|(\mathcal O_s)_{ab}\right|^2
	\delta(\omega-E_a+E_b),
	\label{eq:midpointlehmann}
\end{equation}
where $H|a\rangle=E_a|a\rangle$, and we have used the
energy-conserving condition imposed by the delta function.
This representation makes manifest the positivity and
frequency symmetry of the midpoint-weighted spectra.
As we will find in the upcoming section, they are precisely the spectral measures associated with the thermal midpoint inner product, which will provide the starting point for the Krylov construction.

Since $\alpha=\pi T$, we have $\beta\omega/2=\pi\Omega$. Substituting Eq.~\eqref{eq:bulkcomm1} into Eq.~\eqref{eq:KMSconversion}, the hyperbolic factors cancel, giving

\begin{align}
\widetilde\rho_W^{\mathrm S}(\omega)
&=\frac{D_S}{2}|\Gamma(k+i\Omega)|^2,\nonumber\\
\widetilde\rho_W^{\mathrm F}(\omega)
&=\frac{D_F}{2}|\Gamma(k+i\Omega)|^2.
\end{align}
The two midpoint measures thus have identical frequency dependence, differing only by their overall source normalizations.

With $s\in\{\mathrm S,\mathrm F\}$ denoting the
scalar and spinor channels, respectively, the midpoint norms are given by
\begin{equation}
	\cN^s_{\beta,k}  \equiv\int_{-\infty}^{\infty}d\omega
	\widetilde\rho_W^s(\omega)
	=D_s\,2^{1-2k}\pi\alpha\Gamma(2k),
	\label{eq:midpointnorm}
\end{equation}
where we have used the relation $\int_{-\infty}^{\infty}d\Omega\,
|\Gamma(k+i\Omega)|^2
=\frac{2\pi\Gamma(2k)}{2^{2k}}$.
The corresponding normalized measures are
$\rho_{\mathrm W,k}^{s}(\omega)
=\widetilde\rho_{\mathrm W}^{s}(\omega)/\cN^s_{\beta,k}$.

Since the overall coefficients $D_s$, which depend on the boundary-source normalization and quantization, cancel between the midpoint spectra and their total weights, the normalized scalar and fermionic measures coincide. Explicitly, we find
\begin{equation}
	\rho_{\mathrm W,k}^{\mathrm S}(\omega)
	=\rho_{\mathrm W,k}^{\mathrm F}(\omega)
	\equiv\rho_k(\omega),
\end{equation}
where
\begin{equation}
	\rho_k(\omega)=
	\frac{2^{2k-2}\left|\Gamma\left(k+
		\dfrac{ i\omega}{2\alpha}\right)\right|^2}
	{\pi\alpha\Gamma(2k)}.
	\label{eq:measurematch}
\end{equation}

The measure $\rho_k$ is even, positive, and normalized. Thus, the two probes have identical complete normalized frequency distributions, not merely matching asymptotic behavior or selected relaxation poles.

The scalar result is consistent with the general-dimensional propagator construction of Ref.~\cite{Aguilar-Gutierrez:2025kmw}, while its BF response was obtained explicitly in Ref.~\cite{Alishahiha:2026bux}. The matched fermionic result establishes the corresponding scalar-spinor equivalence.


\subsection{Exact chain and solution}
\label{sec:chain:exact}

After establishing that the scalar and fermionic probes have the
same normalized midpoint spectral measure, we now use this common
measure to construct their Krylov dynamics. We work in the space
of operators, where time evolution is generated by the Liouvillian
\begin{equation}
	\mathcal L A=[H,A].
	\label{eq:commonliouvillian}
\end{equation}
The operator space is equipped with the thermal midpoint inner
product
\begin{equation}
	\ip{A}{B}_\beta
	=\frac{1}{Z_\beta}
	\Tr\!\left(\ee^{-\beta H/2}A^\dagger
	\ee^{-\beta H/2}B\right),
	\label{eq:midpointinner}
\end{equation}
and the normalized scalar and fermionic probes serve as the
respective seeds of the Krylov construction. We first show that
both probes induce the same spectral distribution of Liouvillian
frequencies, namely $\rho_k(\omega)$ obtained in
Eq.~\eqref{eq:measurematch}. This determines their Lanczos coefficients and leads to a common Krylov chain. We then exploit its $sl(2,\mathbb R)$ structure to solve the Krylov evolution exactly. Finally, we connect this solution to the evolution of the original scalar and fermionic operators and recover their retarded responses.

Since $H$ is even under fermion parity, the operator evolution of both seeds is generated by the ordinary commutator with $H$.
The anticommutator in Eq.~\eqref{eq:retardedfermion} enters instead in the definition of the fermionic retarded response. Thermal time translations preserve the midpoint inner product, so that $\mathcal L$ is symmetric with respect to this inner product on its natural domain.

To establish the connection between the bulk spectral measure
and the Liouvillian, we normalize the two seeds as
\begin{equation}
	\widehat{\mathcal O}_s
	=\frac{\mathcal O_s}{\sqrt{\mathcal N^s_{\beta,k}}},
	\qquad
	\mathcal N^s_{\beta,k}
	=\ip{\mathcal O_s}{\mathcal O_s}_\beta,
	\qquad s\in\{\mathrm S,\mathrm F\}.
	\label{eq:normalizedseeds}
\end{equation}
The spectral measure of $\mathcal L$ with respect to either
normalized seed is
\begin{equation}
	d\mu_s(\omega)
	=
	\ip{\widehat{\mathcal O}_s}
	{\delta(\omega-\mathcal L)
		\widehat{\mathcal O}_s}_\beta\,d\omega.
	\label{eq:liouvillianspectralmeasure}
\end{equation}
To make its relation to the midpoint-weighted spectral
measure explicit, consider an energy eigenbasis,
$H|a\rangle=E_a|a\rangle$. The operators
$|a\rangle\langle b|$ are eigenoperators of the Liouvillian,
\begin{equation}
	\mathcal L(|a\rangle\langle b|)
	=(E_a-E_b)|a\rangle\langle b|.
\end{equation}
It follows that the spectral measure in
Eq.~\eqref{eq:liouvillianspectralmeasure} admits the Lehmann
representation
\begin{align}
 d\mu_s(\omega)
 &=\frac{1}{Z_\beta\mathcal N^s_{\beta,k}}
   \sum_{a,b}e^{-\beta(E_a+E_b)/2}
   \left|(\mathcal O_s)_{ab}\right|^2\nonumber\\
 &\qquad\times\delta(\omega-E_a+E_b)\,d\omega\nonumber\\
 &=\frac{e^{-\beta\omega/2}W_s^>(\omega)}
 {\mathcal N^s_{\beta,k}}\,d\omega.
 \label{eq:liouvillianlehmann}
\end{align}

The thermal weight in the first equality follows directly from the midpoint inner product while the second equality follows directly from \eqref{eq:midpointwightman} and \eqref{eq:midpointlehmann}. Thus the normalized midpoint-weighted Wightman spectrum is precisely the spectral measure of the Liouvillian associated with the corresponding seed, namely,
\begin{equation}
	d\mu_{\mathrm S}(\omega)
	=d\mu_{\mathrm F}(\omega)
	=\rho_k(\omega)\,d\omega.
	\label{eq:commonliouvillianmeasure}
\end{equation}
Thus, although the two probes belong to different operator
sectors, they have the same distribution of Liouvillian
frequencies. This common measure is the input that determines
their Krylov chains.

In particular, the moments of the measure determine the inner
products of successive Liouvillian actions on either seed:
\begin{equation}
	\mu_n
	=
	\ip{\widehat{\mathcal O}_s}
	{\mathcal L^n\widehat{\mathcal O}_s}_\beta
	=
	\int_{\mathbb R}\omega^n\rho_k(\omega)\,d\omega.
	\label{eq:liouvillianmoments}
\end{equation}
These moments determine the orthogonal-polynomial
decomposition underlying the Lanczos procedure. Since
$\rho_k(\omega)$ is even, the associated orthogonal
polynomials have definite parity, and the diagonal Lanczos
coefficients vanish. The off-diagonal coefficients follow
from the Meixner--Pollaczek recurrence associated with
$\rho_k(\omega)$. The resulting Jacobi operator on the
abstract Krylov basis $\ket n$, $n=0,1,\ldots$, is
\begin{equation}
	\begin{gathered}
		K\ket n=b_{n+1}\ket{n+1}+b_n\ket{n-1},\\
		b_n=\alpha\sqrt{n(n+2k-1)},\qquad n\geq1,
	\end{gathered}
	\label{eq:exactbonds}
\end{equation}
with $b_0=0$ and $\alpha=\pi T$.  This abstract chain is related to the original scalar and fermionic operator sectors as follows. Repeated applications of
the Liouvillian to either seed generate its cyclic operator
space,
\begin{equation}
	\mathcal H_s^{\mathrm{cyc}}
	=
	\overline{\operatorname{span}
		\{\mathcal L^n\widehat{\mathcal O}_s:n\geq0\}},
	\qquad s\in\{\mathrm S,\mathrm F\}.
	\label{eq:cyclicspaces}
\end{equation}
Since the two seeds have the same spectral measure, they
are associated with the same orthonormal polynomials
$P_n(\omega)$, normalized with $P_0=1$. These polynomials
define maps from the abstract Krylov chain to the two
cyclic operator spaces:
\begin{equation}
	\mathcal V_s\ket n
	=P_n(\mathcal L)\widehat{\mathcal O}_s,
	\qquad
	\mathcal L\mathcal V_s=\mathcal V_sK.
	\label{eq:cyclicchainmap}
\end{equation}
Each map preserves the thermal inner product and extends
to a unitary map from the abstract chain onto the
corresponding completed cyclic space. Consequently, the
action of the Liouvillian within either cyclic space is
represented by the same Jacobi operator $K$. The scalar
and fermionic spaces nevertheless retain the parity of
their respective seeds. Thus, the two probes have
identical Lanczos coefficients and complete cyclic
evolution, without identifying their full operator spaces
or the microscopic Hamiltonian $H$ with the chain
operator. The spectral construction of the Jacobi operator, its self-adjoint realization, and the extension of the maps $\mathcal V_s$ to the completed cyclic spaces are detailed in Appendix~\ref{app:chain}.

The form of the Lanczos coefficients reveals an underlying
$sl(2,\mathbb R)$ structure. In particular, the chain can
be realized in a positive lowest-weight representation of
$\widetilde{SL}(2,\mathbb R)$, with weight $k>0$. The
generators act on the Krylov basis as
\begin{align}
	L_0\ket n&=(n+k)\ket n,\nonumber\\
	L_+\ket n&=\sqrt{(n+1)(n+2k)}\,\ket{n+1},\nonumber\\
	L_-\ket n&=\sqrt{n(n+2k-1)}\,\ket{n-1},
	\label{eq:rep}
\end{align}
and satisfy
$[L_0,L_\pm]=\pm L_\pm$ and
$[L_+,L_-]=-2L_0$, with Casimir $k(k-1)$.
The Jacobi operator therefore takes the simple form
\begin{equation}
	K=\alpha(L_++L_-).
\end{equation}
While the compact generator $L_0$ has a discrete spectrum,
the noncompact generator $K$ has a purely absolutely
continuous spectrum on $\mathbb R$.

This algebraic realization allows us to solve the Krylov
evolution exactly. Starting from the seed state $\ket 0$,
we write
\begin{equation}
	\ket{\mathcal O(t)}
	=e^{-iKt}\ket0
	=\sum_{n\geq0}\psi_n(t)\ket n.
\end{equation}
The resulting amplitudes and seed autocorrelation are
\cite{Parker:2018yvk,Dymarsky:2021bjq,Caputa:2021,Caputa:2021sib}
\begin{align}
	\psi_n(t)
	&=(-i)^n\sqrt{\frac{(2k)_n}{n!}}\,
	\tanh^n(\alpha t)\sech^{2k}(\alpha t),
	\nonumber\\
	C_k(t)
	&=\langle0|e^{-iKt}|0\rangle
	=\sech^{2k}(\alpha t),
	\label{eq:psin}
\end{align}
where $(a)_n=\Gamma(a+n)/\Gamma(a)$.
Under the operator--chain map defined in Eq.~\eqref{eq:cyclicchainmap}, this evolution convention corresponds to
$e^{-it\mathcal L}A=e^{-iHt}Ae^{iHt}$.
Conventional Heisenberg evolution uses the opposite sign;
reversing the convention complex-conjugates the amplitudes
and leaves their probabilities unchanged.

The exact chain evolution also determines the resolvent
associated with the common spectral measure:
\begin{equation}
	\begin{aligned}
		m_k^+(z)
		&=\int_{\mathbb R}
		\frac{\rho_k(\omega)}{z-\omega}\,d\omega\\
		&=-i\int_0^\infty e^{izt}C_k(t)\,dt,
		\qquad \operatorname{Im}z>0.
	\end{aligned}
	\label{eq:resolvent_def}
\end{equation}
Its spectral density is recovered through
\begin{equation}
	\rho_k(\omega)
	=-\frac{1}{\pi}
	\operatorname{Im}m_k^+(\omega+i0).
	\label{eq:resolvent_inversion}
\end{equation}
The normalization of the measure implies
$z\,m_k^+(z)\to1$ along the positive imaginary axis.
An explicit expression for the resolvent, including the
BF case, is given in Appendix~\ref{app:chain}.

Finally, we return to the physical retarded responses.
Although the two probes share the same normalized chain
measure, their retarded spectral densities differ because
of their bosonic and fermionic statistics. Restoring the
normalizations and the corresponding KMS factors gives
\begin{align}
	\rho_{\mathrm S}(\omega)
	&=2\mathcal N^{\mathrm S}_{\beta,k}
	\sinh\!\left(\frac{\beta\omega}{2}\right)\rho_k(\omega),
	\nonumber\\
	\rho_{\mathrm F}(\omega)
	&=2\mathcal N^{\mathrm F}_{\beta,k}
	\cosh\!\left(\frac{\beta\omega}{2}\right)\rho_k(\omega).
	\label{eq:responsefromchain}
\end{align}
Thus, both physical responses are reconstructed from the
same exact Krylov chain, with their differences entering
through the statistics-dependent thermal factors and the
overall source normalizations. The full retarded functions
follow from the corresponding dispersion integrals,
including any subtractions required by their high-frequency
behavior. The thermal factors must therefore be applied
to the spectral densities inside these integrals;
multiplying the seed resolvent $m_k^+(z)$ by a thermal
factor does not give the physical retarded response.


\section{Global scalar and spinor realizations}
\label{sec:global}

The common thermal measure derived in the previous section fixes
the Lanczos coefficients and chain amplitudes for both probes.
In this section we realize the abstract chain physically in
AdS$_2$. The construction has three steps. First, each chain state
$\ket n$ is matched with the $n$th global mode of the field.
Second, the chain Hamiltonian $K$ is matched with the AdS$_2$
boost, which the thermal exterior sees as time translation.
Third, summing the modes with the chain amplitudes gives the
bulk wavepacket in closed form. The resulting field
configurations provide the spatial profiles needed to compare
local norm densities.

We work on the universal cover of AdS$_2$, on which the global
time $\tau$ runs over the whole real line, with metric
\begin{equation}
	d s^2=\ell^2\sec^2\sigma(- d\tau^2+ d\sigma^2),
	\quad |\sigma|<\pi/2,\quad \tau\in\mathbb R.
	\label{eq:globalmetric}
\end{equation}
Throughout this section, we set the canonical bulk action
normalizations to unity; any common positive rescaling of the
action is absorbed into the normalization of the corresponding
unit modes. Appendix~\ref{app:globalmodes} specifies the boundary
conditions.

We reserve $L_0,L_\pm$ for the abstract conformal chain. Their
bulk realizations are denoted by
$L_0^{\mathrm S},L_\pm^{\mathrm S}$ for the scalar and
$L_0^{\mathrm F},L_\pm^{\mathrm F}$ for the spinor. The index
$s\in\{\mathrm S,\mathrm F\}$ refers to either sector, and
formulas carrying this index hold for both fields. The
Hamiltonian subscripts $G$ and $B$ denote global-time and boost
evolution, respectively.

\subsection{Normalized modes}
\label{sec:global:modes}

\subsubsection{Scalar field}

For two complex scalar configurations $\varphi_1(\tau,\sigma)$ and $\varphi_2(\tau,\sigma)$, the Klein--Gordon inner product on a constant-$\tau$ slice is
\begin{equation}
	(\varphi_1,\varphi_2)_{\KG}
	= i\int_{-\pi/2}^{\pi/2}
	\left[\varphi_1^*\partial_\tau\varphi_2
	-(\partial_\tau\varphi_1^*)\varphi_2\right] d\sigma.
	\label{eq:KG}
\end{equation}
This product is conserved for solutions of the Klein--Gordon equation and provides the normalization for the positive-frequency modes. Positive-frequency modes are those of positive global energy; they span the one-particle space.

The normalizable positive-frequency solutions with conformal falloff $\cos^k\sigma$ at both boundaries $\sigma=\pm\pi/2$ (the boundary behavior set by the conformal weight $k$) are~\cite{Higuchi:2021fxg}
\begin{align}
	u_n&=A_{n,k}\ee^{- i(n+k)\tau}\cos^k\sigma\,
	C_n^{(k)}(\sin\sigma),\nonumber\\
	A_{n,k}&=2^{k-1}\Gamma(k)
	\sqrt{\frac{n!}{\pi\Gamma(n+2k)}},
	\label{eq:scalarmodes}
\end{align}
where $C_n^{(k)}$ are Gegenbauer polynomials. These modes form a complete orthonormal basis of the positive-frequency solution space:
\begin{equation}
	(u_n,u_m)_{\KG}=\delta_{nm}.
	\label{eq:modeorthonormality}
\end{equation}
The generator $L_0^{\mathrm S}= i\partial_\tau$ is the compact generator of global time translation. The modes diagonalize it with eigenvalues $n+k$, the dimensionless global energy; hence, $n$ labels the excitation level above the lowest-weight state.

The dimensionless $SL(2,\mathbb R)$ generators act on scalar fields as
\begin{equation}
	L_0^{\mathrm S}= i\partial_\tau,\qquad
	L_\pm^{\mathrm S}=\ee^{\mp i\tau}
	\left( i\sin\sigma\,\partial_\tau
	\mp\cos\sigma\,\partial_\sigma\right).
	\label{eq:scalargenerators}
\end{equation}
Their action on the normalized modes is
\begin{align}
	L_0^{\mathrm S}u_n&=(n+k)u_n,\nonumber\\
	L_+^{\mathrm S}u_n&=\sqrt{(n+1)(n+2k)}\,u_{n+1},\nonumber\\
	L_-^{\mathrm S}u_n&=\sqrt{n(n+2k-1)}\,u_{n-1}.
	\label{eq:scalarladders}
\end{align}
The scalar mode space therefore realizes the same positive discrete-series representation as the abstract Krylov chain, with identical ladder coefficients to those in Eq.~\eqref{eq:rep}.

\subsubsection{Neutral spinor}

Let $v(\tau,\sigma)$ denote the physical two-component Dirac field
in the orthonormal frame
$e^0=\ell\sec\sigma\, d\tau$,
$e^1=\ell\sec\sigma\, d\sigma$.
Its conserved inner product on a constant-$\tau$ slice is
\begin{equation}
	(v,w)_D=\int_{-\pi/2}^{\pi/2}
	\frac{\ell}{\cos\sigma}\,v^\dagger w\, d\sigma.
	\label{eq:Diracnorm}
\end{equation}
The weight $\ell/\cos\sigma$ comes from the frame above and
makes this product the time component of the conserved Dirac
current. We use $v_n$ for physical modes normalized in this
product, in parallel with the Klein--Gordon-normalized scalar
modes $u_n$.

In the Clifford convention $\gamma^0= i\sigma_1$,
$\gamma^1=-\sigma_3$, define
\begin{equation}
	\mathscr D_\sigma=\partial_\sigma+\tfrac12\tan\sigma.
	\label{eq:spinor_covariant_derivative}
\end{equation}
The covariant Dirac equation is
\begin{equation}
	\left( i\sigma_1\partial_\tau-\sigma_3\mathscr D_\sigma
	-\mu\sec\sigma\right)v=0,
	\label{eq:globalDirac}
\end{equation}
or $ i\partial_\tau v=H_G^{\mathrm F}v$, with
\begin{equation}
	H_G^{\mathrm F}=
	\begin{pmatrix}
		0&-\mathscr D_\sigma+\mu\sec\sigma\\
		\mathscr D_\sigma+\mu\sec\sigma&0
	\end{pmatrix}.
	\label{eq:globalDiracH}
\end{equation}
On solutions of the Dirac equation, this spatial Hamiltonian acts as
$H_G^{\mathrm F}v=L_0^{\mathrm F}v= i\partial_\tau v$.
It generates evolution in the dimensionless global time $\tau$;
physical global energies are obtained by dividing its eigenvalues
by $\ell$.

The term $\tfrac12\tan\sigma$ in $\mathscr D_\sigma$ comes from the
conformal factor $\sec\sigma$ of the metric (a spin-connection
term). Together with the weight in Eq.~\eqref{eq:Diracnorm}, it
makes $H_G^{\mathrm F}$ symmetric for the boundary conditions of
Appendix~\ref{app:globalmodes}. We choose the signed mass parameter
$\mu=k-\tfrac12$ and the invariant reflecting domain specified
in Appendix~\ref{app:globalmodes}. Its retained physical falloff is
$\cos^k\sigma$: standard for $k>\tfrac12$, and the
positive-weight alternate falloff for $0<k<\tfrac12$.
The massless modes at $k=\tfrac12$ select the domain continuously.
Mass-sign changes and boundary quantization are distinguished in the
appendix.

The normalizable positive-frequency modes obeying
$H_G^{\mathrm F}v_n=(n+k)v_n$ are~\cite{Blanco:2022quy}
\begin{align}
	&v_n=N_{n,k}\ee^{- i(n+k)\tau}\cos^k\sigma
	\begin{pmatrix}
		\sqrt{1+\sin\sigma}\,P_n^{(k-1,k)}(\sin\sigma)\\
		\sqrt{1-\sin\sigma}\,P_n^{(k,k-1)}(\sin\sigma)
	\end{pmatrix},\nonumber\\
	&N_{n,k}=\frac{\sqrt{n!\Gamma(n+2k)}}
	{2^k\sqrt{\ell}\,\Gamma(n+k)},
	\label{eq:spinormodes}
\end{align}
where $P_n^{(a,b)}(\sin\sigma)$ are Jacobi
polynomials. They form a complete orthonormal basis of the selected
positive-frequency solution space:
\begin{equation}
	(v_m,v_n)_D
	=\int_{-\pi/2}^{\pi/2}\frac{\ell}{\cos\sigma}
	v_m^\dagger v_n\, d\sigma=\delta_{mn}.
	\label{eq:spinormodeorthonormality}
\end{equation}

Spinors transform under an AdS$_2$ isometry through the spinorial
Lie derivative, which includes the rotation of the local frame. For
a Killing vector $\xi^\mu$,
\begin{equation}
	\mathscr L_\xi v
	=\xi^\mu\nabla_\mu v
	+\tfrac14(\nabla_\mu\xi_\nu)\gamma^\mu\gamma^\nu v.
	\label{eq:spinLie}
\end{equation}
Its action for the three AdS$_2$ Killing generators is
\begin{align}
	&L_0^{\mathrm F}= i\partial_\tau,\nonumber\\
	&L_\pm^{\mathrm F}=\ee^{\mp i\tau}
	\left[ i\sin\sigma\,\partial_\tau
	\mp\cos\sigma\,\partial_\sigma
	+ i\cos\sigma\,\Sigma^{01}\right],
	\label{eq:spingenerators}
\end{align}
where $\Sigma^{01}=\tfrac14[\gamma^0,\gamma^1]=-\sigma_2/2$.
The first two terms reproduce the scalar orbital action, while the
last term accounts for spin. These generators act directly on the
normalized modes $v_n$:
\begin{align}
	L_0^{\mathrm F}v_n&=(n+k)v_n,\nonumber\\
	L_+^{\mathrm F}v_n&=\sqrt{(n+1)(n+2k)}\,v_{n+1},\nonumber\\
	L_-^{\mathrm F}v_n&=\sqrt{n(n+2k-1)}\,v_{n-1}.
	\label{eq:spinorladders}
\end{align}
Thus the physical spinor modes realize the same positive
discrete-series representation as the scalar modes and the abstract
chain. Their Casimir is
$k(k-1)=m_{\mathrm F}^2\ell^2-\tfrac14$, and their ladder
coefficients agree with Eq.~\eqref{eq:rep}.

\subsection{The unitary mode map and the operator--chain--bulk correspondence}
\label{sec:global:intertwiner}

The normalized global modes give a direct physical realization of
the Krylov chain. The $n$th chain state corresponds to the $n$th
positive-global-frequency mode of the scalar or Dirac field,
with global energy $(k+n)/\ell$. A superposition along the chain
therefore describes a bulk wavepacket, and, as we will show,
motion along the chain
describes how the amplitudes of its global modes change under a
bulk boost.

We work with $k>0$ and $T>0$, using the thermal KMS conditions and
the symmetry-preserving boundary conditions specified above,
including the endpoint prescriptions at $k=\tfrac12$. The
Krylov level is measured by
\begin{equation}
	\widehat N=\sum_{n\ge0}n\,\ket n\bra n,
	\label{eq:numberoperator}
\end{equation}
and its bulk interpretation follows from the mode maps
\begin{equation}
	\cU_{\mathrm S}\ket n=u_n,\qquad
	\cU_{\mathrm F}\ket n=v_n.
	\label{eq:modemaps}
\end{equation}
Here $u_n$ and $v_n$ are the normalized physical scalar and spinor
modes. These maps preserve the physical inner products: a chain
state and its bulk image have the same normalization and the same
mode amplitudes. Since the modes form complete orthonormal sets,
both maps are unitary.

The matching ladder coefficients relate the abstract generators to
their bulk realizations through
\begin{equation}
	\cU_sL_0\cU_s^{-1}=L_0^s,\qquad
	\cU_sL_\pm\cU_s^{-1}=L_\pm^s.
	\label{eq:generatormodemap}
\end{equation}
The abstract chain Hamiltonian $K=\alpha(L_++L_-)$ and level
operator $\widehat N=L_0-k$ therefore become the bulk boost
$H_B^s=\alpha(L_+^s+L_-^s)$ and the compact excitation generator
$L_0^s-k$. The boost mixes neighboring global modes with exactly
the same coefficients as the chain Hamiltonian, giving
\begin{equation}
	\cU_sK\cU_s^{-1}=H_B^s,\qquad
	\cU_s\widehat N\cU_s^{-1}=L_0^s-k.
	\label{eq:intertwining}
\end{equation}
The first relation identifies chain evolution with the bulk boost
generated by $H_B^s$. The second identifies the Krylov level with
the global excitation energy: increasing $n$ by one raises the
mode energy by $1/\ell$ above the lowest value $k/\ell$.

The thermal response calculation supplies the connection to
operator evolution. The map $\mathcal V_s$ in
Eq.~\eqref{eq:cyclicchainmap} associates each chain basis
state with the corresponding normalized Krylov operator
$P_n(\mathcal L)\widehat{\mathcal O}_s$. Combining this map with the
bulk mode map gives
\begin{equation}
	\begin{gathered}
		\mathcal W_s=\cU_s\mathcal V_s^{-1}:
		\mathcal H_s^{\rm cyc}\longrightarrow\mathcal H_s^+,\\
		\mathcal W_sP_n(\mathcal L)\widehat{\mathcal O}_s
		=\begin{cases}
			u_n,&s=\mathrm S,\\
			v_n,&s=\mathrm F.
		\end{cases}
	\end{gathered}
	\label{eq:compositemodemap}
\end{equation}
Here $\mathcal H_s^{\rm cyc}$ is the operator sector generated
from the thermal seed, and $\mathcal H_s^+$ is the corresponding
space of positive-global-frequency bulk states. The common
thermal spectral measure fixes the normalization and overlaps
of the Krylov operators, making $\mathcal W_s$ unitary. Each
normalized Krylov operator is thus identified with a physical
bulk mode. The completed chain space is
$\ell^2(\mathbb N_0)=\overline{\operatorname{span}\{\ket n:n\ge0\}}$.
The three maps fit together as
\begin{equation}
 \mathcal H_s^{\rm cyc}
 \xleftarrow{\;\mathcal V_s\;}
 \ell^2(\mathbb N_0)
 \xrightarrow{\;\cU_s\;}
 \mathcal H_s^+,
 \label{eq:mapdiagram}
\end{equation}
and $\mathcal W_s$ is their composition.

Within this operator sector, the Liouvillian is represented by
the bulk boost generator,
\begin{equation}
	\mathcal W_s\,\mathcal L\,\mathcal W_s^{-1}=H_B^s,
	\qquad s\in\{\mathrm S,\mathrm F\}.
	\label{eq:fullcorrespondence}
\end{equation}
Evolving a thermal operator and then mapping it to the bulk
therefore gives the same result as first constructing its bulk
wavepacket and then evolving that wavepacket with the boost:
\begin{equation}
	\mathcal W_s e^{- i t\mathcal L}\mathcal W_s^{-1}
	=e^{- i tH_B^s},\qquad t\in\mathbb R.
	\label{eq:completecyclicevolution}
\end{equation}
In words: evolving the operator with the Liouvillian is the same as
boosting its bulk wavepacket. This equality applies to arbitrary normalizable wavepackets,
including superpositions of infinitely many modes.
Appendices~\ref{app:chain} and~\ref{app:globalmodes} give the
spectral, convergence, and boundary-condition checks underlying
these relations.

The bulk generators $H_B^s=\alpha(L_+^s+L_-^s)$ describe the
same geometric motion in both sectors, associated with the AdS$_2$
boost Killing vector
\begin{equation}
	B=\cos\tau\sin\sigma\,\partial_\tau
	+\sin\tau\cos\sigma\,\partial_\sigma.
	\label{eq:bulkboost}
\end{equation}
For the scalar field, the boost acts through the directional
derivative along this flow,
\begin{equation}
	H_B^{\mathrm S}=2 i\alpha\,B^\mu\partial_\mu.
	\label{eq:bulkboostS}
\end{equation}
For the physical spinor, the same spacetime motion also
transforms the spinor components, giving
\begin{equation}
	H_B^{\mathrm F}=2 i\alpha\,\mathscr L_B,
	\label{eq:bulkboostF}
\end{equation}
where $\mathscr L_B$ is the spinorial Lie derivative defined in
Eq.~\eqref{eq:spinLie}. The scalar and spinor thus undergo the
same geometric boost, represented according to the
transformation properties of each field.

In the right wedge, the boost flow coincides with thermal
exterior-time evolution, with $\partial_{t_B}=2\alpha B$ and
surface gravity $2\alpha$. The global and exterior coordinates
are related by
\begin{equation}
	\frac r{r_h}=\frac{\cos\tau}{\cos\sigma},\qquad
	\tanh(2\alpha t_B)=\frac{\sin\tau}{\sin\sigma}.
	\label{eq:chart}
\end{equation}
The chain dynamics therefore has a definite spacetime
interpretation: it tracks the evolution of a bulk matter
wavepacket along this boost flow.

\begin{figure}[h]
	\centering
	\resizebox{\columnwidth}{!}{
		\begin{tikzpicture}[x=1cm,y=1cm,font=\small,
			line cap=round,line join=round,>=Latex]
			\definecolor{adsInk}{HTML}{253340}
			\definecolor{adsMuted}{HTML}{77828A}
			\definecolor{adsLeft}{HTML}{EAF2F8}
			\definecolor{adsRight}{HTML}{FCF0E5}
			\definecolor{adsInterior}{HTML}{F5F5F3}
			\definecolor{adsSlice}{HTML}{7957A1}
			\definecolor{adsBoost}{HTML}{297D81}
			\definecolor{adsTime}{HTML}{B57527}
			\definecolor{adsScalar}{HTML}{246BA0}
			\definecolor{adsSpinor}{HTML}{C36235}
			\pgfmathsetmacro{\adsT}{(exp(4)-1)/(exp(4)+1)}
			\begin{scope}[shift={(3.8,6.1)},x=3.25cm,y=3.25cm]
				\fill[adsInterior] (-1,-1.12) rectangle (1,1.12);
				\fill[adsLeft] (0,0)--(-1,1)--(-1,-1)--cycle;
				\fill[adsRight] (0,0)--(1,-1)--(1,1)--cycle;
				\draw[adsInk,line width=0.9pt,<->] (-1,-1.15)--(-1,1.15);
				\draw[adsInk,line width=0.9pt,<->] (1,-1.15)--(1,1.15);
				\node[text=adsMuted] at (0,1.145) {$\vdots$};
				\node[text=adsMuted] at (0,-1.10) {$\vdots$};
				
				\draw[adsInk,dashed,line width=0.65pt] (-1,-1)--(1,1);
				\draw[adsInk,dashed,line width=0.65pt] (-1,1)--(1,-1);
				\node[rotate=45,text=adsInk,fill=adsInterior,inner sep=1pt,
				font=\footnotesize] at (0.40,0.49) {Horizon};
				\foreach \rr in {1.45,2.65}{
					\foreach \side in {-1,1}{
						\draw[adsBoost,line width=0.65pt,domain=-90:90,samples=101,variable=\u]
						plot ({\side*acos(cos(\u)/\rr)/90},{\u/90});
						\pgfmathsetmacro{\ua}{\side*1}
						\pgfmathsetmacro{\ub}{\side*13}
						\draw[adsBoost,line width=0.9pt,-{Latex[length=1.65mm]}]
						({\side*acos(cos(\ua)/\rr)/90},{\ua/90})
						--({\side*acos(cos(\ub)/\rr)/90},{\ub/90});
					}
				}
				\draw[adsTime,line width=0.9pt,densely dashed,
				domain=-1:1,samples=151,variable=\u]
				plot (\u,{asin(\adsT*sin(90*\u))/90});
				\draw[adsSlice,line width=1.6pt] (-1,0)--(1,0);
				\filldraw[fill=adsInk,draw=white,line width=0.4pt] (0,0) circle (1.6pt);
				\node[anchor=north,text=adsInk,inner sep=1pt] at (0,-0.07) {$O$};
				\node[anchor=south,text=adsSlice,fill=adsLeft,inner sep=1pt]
				at (-0.24,0.015) {$\Sigma_0$};
				\node[anchor=north,text=adsSlice,fill=adsLeft,inner sep=1pt,
				font=\footnotesize] at (-0.52,-0.035) {$X<0$};
				\node[anchor=north,text=adsSlice,fill=adsRight,inner sep=1pt,
				font=\footnotesize] at (0.52,-0.035) {$X>0$};
				\node[text=adsInk,fill=white,inner sep=2pt] at (-0.68,0.39) {L exterior};
				\node[text=adsInk,fill=white,inner sep=2pt] at (0.68,-0.39) {R exterior};
				\node[text=adsMuted,font=\footnotesize] at (0,0.90) {Future interior};
				\node[text=adsMuted,font=\footnotesize] at (0,-0.90) {Past interior};
				\draw[adsMuted,line width=0.6pt,-{Latex[length=1.6mm]}]
				(-0.04,0.35)--(-0.04,0.69);
				\node[anchor=west,text=adsMuted] at (0.015,0.65) {$\tau$};
				\node[text=adsBoost,fill=adsRight,inner sep=0.8pt] at (0.63,0.18) {$t_B$};
				\node[text=adsBoost,fill=adsLeft,inner sep=0.8pt] at (-0.68,-0.25) {$t_B$};
				
				\foreach \u/\lab in {-1/{-\pi/2},0/{0},1/{\pi/2}}{
					\node[anchor=east,text=adsMuted,font=\footnotesize,inner sep=2pt]
					at (-1.025,\u) {$\lab$};
					\node[anchor=north,text=adsInk,font=\footnotesize,inner sep=2pt]
					at (\u,-1.16) {$\lab$};
				}
				\node[text=adsInk] at (-1.15,0.74) {$\tau$};
				\node[text=adsInk] at (1.25,-1.21) {$\sigma$};
			\end{scope}
			\draw[adsBoost,line width=0.8pt,-{Latex[length=1.7mm]}]
			(0.75,1.75)--(1.45,1.75);
			\node[anchor=west,text=adsInk] at (1.57,1.75) {Boost};
			\draw[adsTime,densely dashed,line width=0.9pt] (3.6,1.75)--(4.3,1.75);
			\node[anchor=west,text=adsInk] at (4.42,1.75) {Boosted slice};
			\draw[adsSlice,line width=1.6pt] (0.75,1.15)--(1.45,1.15);
			\node[anchor=west,text=adsInk] at (1.57,1.15) {Evaluation slice};
			
		\end{tikzpicture}
	}
	\caption{
		A central portion of the universal-cover conformal strip.
		The dashed horizons meet at the bifurcation point $O$ and
		bound the left and right thermal exteriors.
		Teal arrows follow the constant-$r$ coordinate boost generated
		by Eq.~\eqref{eq:bulkboost}, future-directed on the right and
		past-directed on the left.
		The purple line is the fixed evaluation slice $\Sigma_0$ at
		$\tau=0$; the ochre dashed curve is its image under the
		positive coordinate boost at $2\alpha t_\star=2$.
		The signs of the rescaled spatial coordinate $X$, defined in
		Eq.~\eqref{eq:exactX}, label the two exterior halves of
		$\Sigma_0$.}
	\label{fig:global-boost-geometry}
\end{figure}
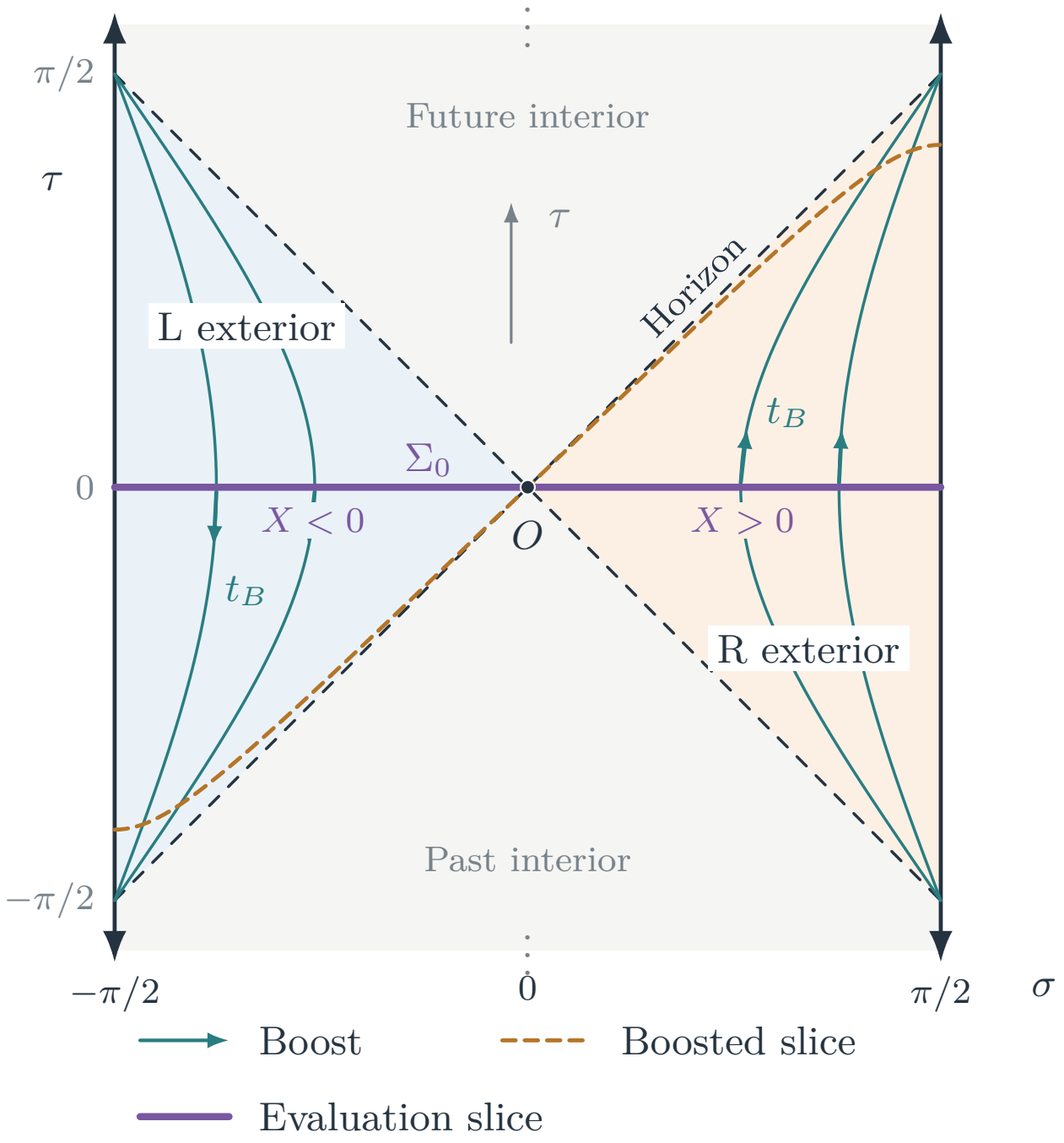

Figure~\ref{fig:global-boost-geometry} locates the thermal
exteriors within the global conformal strip and displays the
associated boost flow. The reference slice $\Sigma_0$ at
$\tau=0$ joins the two exterior halves at the bifurcation point
$O$; this is the complete global slice used below to compare
the coherent packets.

The chain seed $\ket0$ corresponds to the lowest
positive-global-frequency one-particle mode, rather than the
field vacuum or a boundary source. Positive global frequency
does not imply positive boost frequency, since global time
translations and boosts describe different motions in AdS$_2$.
Accordingly, $L_0^s$, which is compact, has the discrete spectrum
$k+\mathbb N_0$, while the non-compact boost generator $H_B^s$ has
a continuous spectrum covering the real line.

Finally, the second relation in Eq.~\eqref{eq:intertwining}
identifies Krylov complexity with the mean global excitation
energy. With $E_G^s=L_0^s/\ell$, a normalized state with finite
mean global energy satisfies
\begin{equation}
	\CK=\ell\langle E_G^s\rangle-k.
	\label{eq:complexityenergy}
\end{equation}
In words, Krylov complexity is the mean excitation energy of the
packet above the lowest mode, in units of $1/\ell$. Transfer of
wavepacket weight toward higher global modes therefore increases
it.
The scalar energy correspondence was derived in
Ref.~\cite{Li:2026pdh}. Here the thermal spectral matching and
the normalized physical mode construction establish this
relation for both scalar and spinor fields, as part of the
same operator--chain--bulk correspondence.

Once the chain representation and a chosen bulk realization,
including its invariant boundary conditions, are fixed, a unitary
intertwiner of the full irreducible $\mathfrak{sl}(2,\mathbb R)$
action is unique up to an overall phase. This uniqueness does not
select the bulk field or its local observables from the chain alone.
The common thermal measure fixes the cyclic dynamics, while the
specified bulk realization determines how that dynamics is
represented by local fields. Table~\ref{tab:dictionary} summarizes
the resulting dictionary.

\begin{table}[t]
	\begin{tabular}{lll}
		\hline\hline
		Operator space & Chain & Bulk \\
		\hline
		$P_n(\mathcal L)\widehat{\mathcal O}_s$ & $\ket n$ & $u_n$ / $v_n$ \\
		seed $\widehat{\mathcal O}_s$ & $\ket 0$ & $u_0$ / $v_0$ \\
		Liouvillian $\mathcal L$ & $K=\alpha(L_++L_-)$ & boost $H_B^s$ \\
		level operator & $\widehat N=L_0-k$ & $L_0^s-k$ \\
		complexity & $\langle\widehat N\rangle$ & $\ell\langle E_G^s\rangle-k$ \\
		\hline\hline
	\end{tabular}
    \caption{Operator--chain--bulk dictionary for $s\in\{\mathrm S,\mathrm F\}$.
		Bulk entries are listed as scalar/spinor where they differ.}
	\label{tab:dictionary}
\end{table}


\subsection{Coherent packets}
\label{sec:global:packets}

We now sum the modes with the chain amplitudes. The result is a
compact expression built from a single denominator $D_t$, which
encodes the boost. The unitary maps $\cU_s$ send the abstract
chain state $\ket{O(t)}$ to bulk field configurations through the
mode expansions
\begin{align}
	\Phi_t(\tau,\sigma)
	&=\sum_{n\ge0}\psi_n(t)\,u_n(\tau,\sigma),
	\nonumber\\
	\Psi_t(\tau,\sigma)
	&=\sum_{n\ge0}\psi_n(t)\,v_n(\tau,\sigma),
	\label{eq:packetsum}
\end{align}
for the physical scalar and spinor, respectively. These fields are the
bulk images of the chain evolution, and their spatial profiles will be
studied in the next section. Since the chain amplitudes and the bulk
modes furnish the same $SL(2,\mathbb{R})$ representation, the mode
sums can be evaluated in closed form using standard generating
functions. The scalar construction is also discussed
in~\cite{Li:2026pdh}.

Introduce the denominator
\begin{equation}
	D_t(\tau,\sigma)
	=\cos\tau
	+ i\cosh(2\alpha t)\sin\tau
	+ i\sinh(2\alpha t)\sin\sigma.
	\label{eq:packetdenominator}
\end{equation}
For the scalar, the chain amplitudes are
\begin{equation}
	\psi_n(t)=(- i)^n
	\sqrt{\frac{(2k)_n}{n!}}\,
	\tanh^n(\alpha t)\,\sech^{2k}(\alpha t),
	\label{eq:scalarpsi}
\end{equation}
while the corresponding global modes $u_n$ are given in
Eq.~\eqref{eq:scalarmodes}. The $n$-dependence of the mode normalization is exactly cancelled
by the factor $\sqrt{(2k)_n/n!}$ in $\psi_n$:
\begin{equation}
	\sqrt{\frac{(2k)_n}{n!}}\,A_{n,k}=A_{0,k},
	\label{eq:coefficientcancellation}
\end{equation}
This follows directly from the expression for $A_{n,k}$ in
Eq.~\eqref{eq:scalarmodes} and the Pochhammer identity
$(2k)_n=\Gamma(n+2k)/\Gamma(2k)$. Consequently, after extracting
the $n$-independent factors, the sum reduces to the Gegenbauer
generating function
\begin{equation}
	\sum_{n\ge0}C_n^{(k)}(y)\,q^n
	=(1-2yq+q^2)^{-k}.
	\label{eq:gegenbauergenerating}
\end{equation}
Taking $y=\sin\sigma$ and
$q=- i\tanh(\alpha t)e^{- i\tau}$ gives the closed-form scalar
packet
\begin{equation}
	\Phi_t(\tau,\sigma)
	=A_{0,k}\,
	\frac{\cos^k\sigma}{D_t(\tau,\sigma)^k}.
	\label{eq:scalarpacket}
\end{equation}

For the spinor, the same chain amplitudes $\psi_n(t)$
multiply the Jacobi-polynomial modes $v_n$ given in
Eq.~\eqref{eq:spinormodes}. Jacobi polynomials are not Gegenbauer
polynomials, so the generating function cannot be applied
directly. Instead, we use the Jacobi identity
\begin{equation}
	\frac{(2k)_n}{(k)_n}P_n^{(k-1,k)}(y)
	=C_n^{(k+1/2)}(y)-C_{n-1}^{(k+1/2)}(y),
	\label{eq:spinorgeneratingidentity}
\end{equation}
where $C_{-1}^{(k+1/2)}(y)=0$; exchanging the Jacobi parameters
gives the corresponding identity for the other spinor component, with
the appropriate plus sign. This rewrites each Jacobi polynomial as a
difference of Gegenbauer polynomials, allowing us to apply the
generating function in Eq.~\eqref{eq:gegenbauergenerating} to sum the
series. The resulting spinor packet is
\begin{equation}
	\begin{gathered}
		\Psi_t(\tau,\sigma)
		=
		\frac{N_{0,k}\cos^k\sigma}
		{D_t(\tau,\sigma)^{k+\frac12}}
		\begin{pmatrix}
			\sqrt{1+\sin\sigma}\,A_+(\tau)\\[2pt]
			\sqrt{1-\sin\sigma}\,A_-(\tau)
		\end{pmatrix},
		\\[4pt]
		A_\pm(\tau)
		=\cosh(\alpha t)e^{ i\tau/2}
		\pm i\sinh(\alpha t)e^{- i\tau/2}.
	\end{gathered}
	\label{eq:spinorpacket}
\end{equation}
The packet $\Psi_t$ is normalized in the physical Dirac product
of Eq.~\eqref{eq:Diracnorm}, as follows from mode orthonormality and
$\sum_n|\psi_n(t)|^2=1$.

At $t=0$, the chain amplitudes satisfy
$\psi_n(0)=\delta_{n0}$ and $D_0=e^{ i\tau}$. The packets therefore reduce to their
respective lowest modes:
$\Phi_0=u_0$ and $\Psi_0=v_0$. The complex powers of
$D_t(\tau,\sigma)$ in Eqs.~\eqref{eq:scalarpacket} and
\eqref{eq:spinorpacket} are defined by choosing the branches that
reproduce these lowest modes at $t=0$, then continuing analytically
in $t$.

Three times appear in this section. The parameter $t$ is the
chain evolution time and corresponds, under the bulk map, to an
exterior thermal-time interval $\Delta t_B=t$, with boost
rapidity $2\alpha t$. The exterior time $t_B$ is the thermal time
of Eq.~\eqref{eq:chart}. The global time coordinate $\tau$
specifies the slice on which the resulting packet is evaluated.
We compare the scalar and spinor spatial
profiles on the common reference slice $\tau=0$, varying $t$
while keeping this slice fixed. Thus, at each value of $t$, both
fields have undergone the same amount of boost evolution and
are evaluated at the same global time.

The boost flow and the fixed evaluation slice are illustrated
in Fig.~\ref{fig:global-boost-geometry}.


\section{Distinct spatial laws at identical chain weight}
\label{sec:spatial}

The scalar and spinor probes have identical complex Krylov
amplitudes, but their mode maps assign different local field
configurations to the same abstract chain state. We now determine
the resulting spatial norm profiles and compare their localization
on a common global-time slice. This makes precise which spatial
information is supplied by the matter realization in addition to
the shared Krylov dynamics. The distinction matters for geometric
interpretations involving radial momentum or near-horizon
length~\cite{Dodelson:2025rng,Jeong:2026iac,Li:2025fqz}.


\subsection{Reference slice and exact norm distributions}
\label{sec:spatial:distributions}

The coherent packets are defined on the universal cover of AdS$_2$.
We compare their spatial localization on the common reference slice
$\Sigma_0$ at $\tau=0$, where both exterior regions are manifest and
the scalar and spinor packets yield symmetric, positive densities.
On a general constant-$\tau$ slice, the cross term between
$\cosh(2\alpha t)\sin\tau$ and $\sinh(2\alpha t)\sin\sigma$ in
$|D_t|^2$ makes the profiles asymmetric. The explicit radial
ordering established below refers to $\Sigma_0$.

On the reference slice, the spatial norm densities follow from the respective conserved currents evaluated on the coherent-packet solutions. For the scalar, the density is the time component of the Klein--Gordon current,
\begin{equation}
\varrho_{\mathrm S}
=i\bigl[\Phi_t^*\partial_\tau\Phi_t
-(\partial_\tau\Phi_t^*)\Phi_t\bigr]\big|_{\tau=0},
\label{eq:KGcurrent}
\end{equation}
where $\Phi_t$ is the scalar coherent packet given in Eq.~\eqref{eq:scalarpacket}. For the spinor, the conserved Dirac norm gives the density with respect to $ d\sigma$,
\begin{equation}
\varrho_{\mathrm F}
=\frac{\ell}{\cos\sigma}\,\Psi_t^\dagger\Psi_t\big|_{\tau=0},
\label{eq:Diraccurrent}
\end{equation}
where $\Psi_t$ is the physical spinor packet defined in Eq.~\eqref{eq:spinorpacket}. The scalar density depends on both the field and its time derivative, whereas the Dirac density is quadratic in the spinor field. Substituting the respective packet solutions into these expressions yields the exact spatial profiles
\begin{align}
\varrho_{\mathrm S}(\sigma,t)
&=B_{\mathrm S}\cosh(2\alpha t)\,
\frac{\cos^{2k}\sigma}
{\left[1+\sinh^2(2\alpha t)\sin^2\sigma\right]^{k+1}},
\nonumber\\[2pt]
\varrho_{\mathrm F}(\sigma,t)
&=B_{\mathrm F}\cosh(2\alpha t)\,
\frac{\cos^{2k-1}\sigma}
{\left[1+\sinh^2(2\alpha t)\sin^2\sigma\right]^{k+\frac12}},
\label{eq:localdensities}
\end{align}
where $k>0$ is the representation weight and the normalization constants are
\begin{equation}
B_{\mathrm S}=\frac{\Gamma(k+1)}
{\sqrt{\pi}\,\Gamma(k+1/2)},
\qquad
B_{\mathrm F}=\frac{\Gamma(k+1/2)}
{\sqrt{\pi}\,\Gamma(k)}.
\label{eq:spatialnormalizations}
\end{equation}
These constants ensure unit normalization,
\begin{equation}
\int_{-\pi/2}^{\pi/2}
\varrho_s(\sigma,t)\, d\sigma=1,
\label{eq:densitynormalization}
\end{equation}
for every $t$, as required by conservation of the total norm.

For the illustrated case $k=\tfrac12$, the initial profiles are
$\varrho_{\mathrm S}(\sigma,0)=\tfrac12\cos\sigma$ and
$\varrho_{\mathrm F}(\sigma,0)=1/\pi$.
The flat fermionic profile is a density with respect to $d\sigma$:
the lowest mode in Eq.~\eqref{eq:spinormodes} obeys
$v_0^\dagger v_0=\cos\sigma/(\pi\ell)$, whose spatial factor is
canceled by $\ell/\cos\sigma$ in the Dirac norm.
The spinor field itself remains spatially varying. At general $k$,
the initial density is $B_{\mathrm F}\cos^{2k-1}\sigma$, so this
flat profile is specific to $k=\tfrac12$.

Although both densities are positive for the coherent packets considered here, their positivity has a different status in the two theories. The Dirac density is nonnegative for arbitrary spinor fields, whereas the local Klein--Gordon charge density can be negative for a general complex scalar field. In the present case, its positivity follows from the positive-frequency coherent packet in Eq.~\eqref{eq:scalarpacket}. Accordingly, $\varrho_{\mathrm S}$ should be interpreted as a normalized spatial profile for this packet family rather than as a universal position probability for scalar fields.

The distinct powers of $\cos\sigma$ and of the denominator in Eq.~\eqref{eq:localdensities} reflect the different bulk field realizations. Despite sharing the same Krylov-chain amplitudes, the scalar and spinor packets therefore exhibit different spatial localization profiles. This distinction becomes particularly transparent under an exact change of spatial coordinate.

\begin{figure}[t]
  \centering
  \resizebox{\columnwidth}{!}{
\begin{tikzpicture}[x=1cm,y=1cm,font=\small,
  line cap=round,line join=round,>=Latex]
  \definecolor{adsInk}{HTML}{253340}
  \definecolor{adsMuted}{HTML}{77828A}
  \definecolor{adsLeft}{HTML}{EAF2F8}
  \definecolor{adsRight}{HTML}{FCF0E5}
  \definecolor{adsInterior}{HTML}{F5F5F3}
  \definecolor{adsSlice}{HTML}{7957A1}
  \definecolor{adsBoost}{HTML}{297D81}
  \definecolor{adsTime}{HTML}{B57527}
  \definecolor{adsScalar}{HTML}{246BA0}
  \definecolor{adsSpinor}{HTML}{C36235}
  \pgfmathsetmacro{\adsC}{(exp(2)+exp(-2))/2}
  \pgfmathsetmacro{\adsS}{(exp(2)-exp(-2))/2}
  \begin{axis}[
    at={(10.0cm,3.05cm)},anchor=south west,width=7.45cm,height=4.90cm,
    scale only axis,
    xmin=-1,xmax=1,ymin=0,ymax=2.12,
    axis x line*=bottom,axis y line*=left,
    axis line style={adsMuted,line width=0.5pt},
    tick style={adsMuted,line width=0.45pt},
    xtick={-1,-0.5,0,0.5,1},
    xticklabels={$-\pi/2$,$-\pi/4$,$0$,$\pi/4$,$\pi/2$},
    ytick={0,0.5,1,1.5,2},yticklabels={$0$,$0.5$,$1$,$1.5$,$2$},
    xlabel={$\sigma$},ylabel={$\varrho_s$},
    label style={font=\small,text=adsInk},
    tick label style={font=\footnotesize,text=adsInk},
    xlabel style={at={(axis description cs:0.5,-0.10)},anchor=north},
    ylabel style={at={(axis description cs:-0.085,0.5)},anchor=south},
    clip=true,
  ]
    \path[fill=adsLeft] (axis cs:-1,0) rectangle (axis cs:0,2.12);
    \path[fill=adsRight] (axis cs:0,0) rectangle (axis cs:1,2.12);
    \draw[adsSlice,densely dashed,line width=0.45pt]
      (axis cs:0,0)--(axis cs:0,2.12);
    \addplot[adsScalar,dashed,line width=0.85pt,domain=-1:1,samples=121]
      {cos(90*x)/2};
    \addplot[adsSpinor,dashed,line width=0.85pt,domain=-1:1,samples=2]
      {1/pi};
    \addplot[adsScalar,line width=1.1pt,domain=-1:1,samples=201]
      {\adsC*cos(90*x)/(2*(1+\adsS^2*sin(90*x)^2)^1.5)};
    \addplot[adsSpinor,line width=1.1pt,domain=-1:1,samples=201]
      {\adsC/(pi*(1+\adsS^2*sin(90*x)^2))};
    \node[text=adsInk,font=\footnotesize] at (axis cs:-0.67,1.94) {L};
    \node[text=adsInk,font=\footnotesize] at (axis cs:0.67,1.94) {R};
  \end{axis}

  \draw[adsSlice,line width=0.6pt] (10.0,8.21)--(17.45,8.21);
  \foreach \xx in {-4,-1,0,1,4}{
    \pgfmathsetmacro{\adsTick}{13.725+3.725*atan(\xx/\adsC)/90}
    \draw[adsSlice,line width=0.55pt] (\adsTick,8.21)--(\adsTick,8.32);
    \node[anchor=south,text=adsSlice,font=\footnotesize,inner sep=1.5pt]
      at (\adsTick,8.33) {$\xx$};
  }
  \draw[adsSlice,line width=0.55pt] (10,8.21)--(10,8.32);
  \draw[adsSlice,line width=0.55pt] (17.45,8.21)--(17.45,8.32);
  \node[anchor=south,text=adsSlice,font=\footnotesize,inner sep=1.5pt]
    at (10,8.33) {$-\infty$};
  \node[anchor=south,text=adsSlice,font=\footnotesize,inner sep=1.5pt]
    at (17.45,8.33) {$+\infty$};
  \node[text=adsSlice] at (13.725,8.94) {$X$ at $t_\star$};

  \draw[adsScalar,line width=1.1pt] (10.30,1.75)--(10.88,1.75);
  \node[anchor=west,text=adsInk,font=\footnotesize] at (10.97,1.75) {Scalar};
  \draw[adsSpinor,line width=1.1pt] (13.30,1.75)--(13.88,1.75);
  \node[anchor=west,text=adsInk,font=\footnotesize] at (13.97,1.75) {Spinor};
  \draw[adsMuted,dashed,line width=0.85pt] (10.30,1.15)--(10.88,1.15);
  \node[anchor=west,text=adsInk,font=\footnotesize] at (10.97,1.15) {$t=0$};
  \draw[adsMuted,line width=1.1pt] (13.30,1.15)--(13.88,1.15);
  \node[anchor=west,text=adsInk,font=\footnotesize] at (13.97,1.15) {$t=t_\star$};
\end{tikzpicture}
}
  \caption{
Exact profiles from Eq.~\eqref{eq:localdensities} at
$k=\tfrac12$, for $t=0$ (dashed) and
$2\alpha t_\star=2$ (solid).
Each profile has unit norm on the complete $\tau=0$ slice,
with half in each exterior.
The upper ruler labels the corresponding $X$ positions at
$t_\star$ and applies to the solid curves; the ordinate
remains the density with respect to $d\sigma$.
The origin corresponds to the bifurcation point $O$, while
$X\to\pm\infty$ approaches the two conformal boundaries.}
  \label{fig:spatial-norm-profiles}
\end{figure}
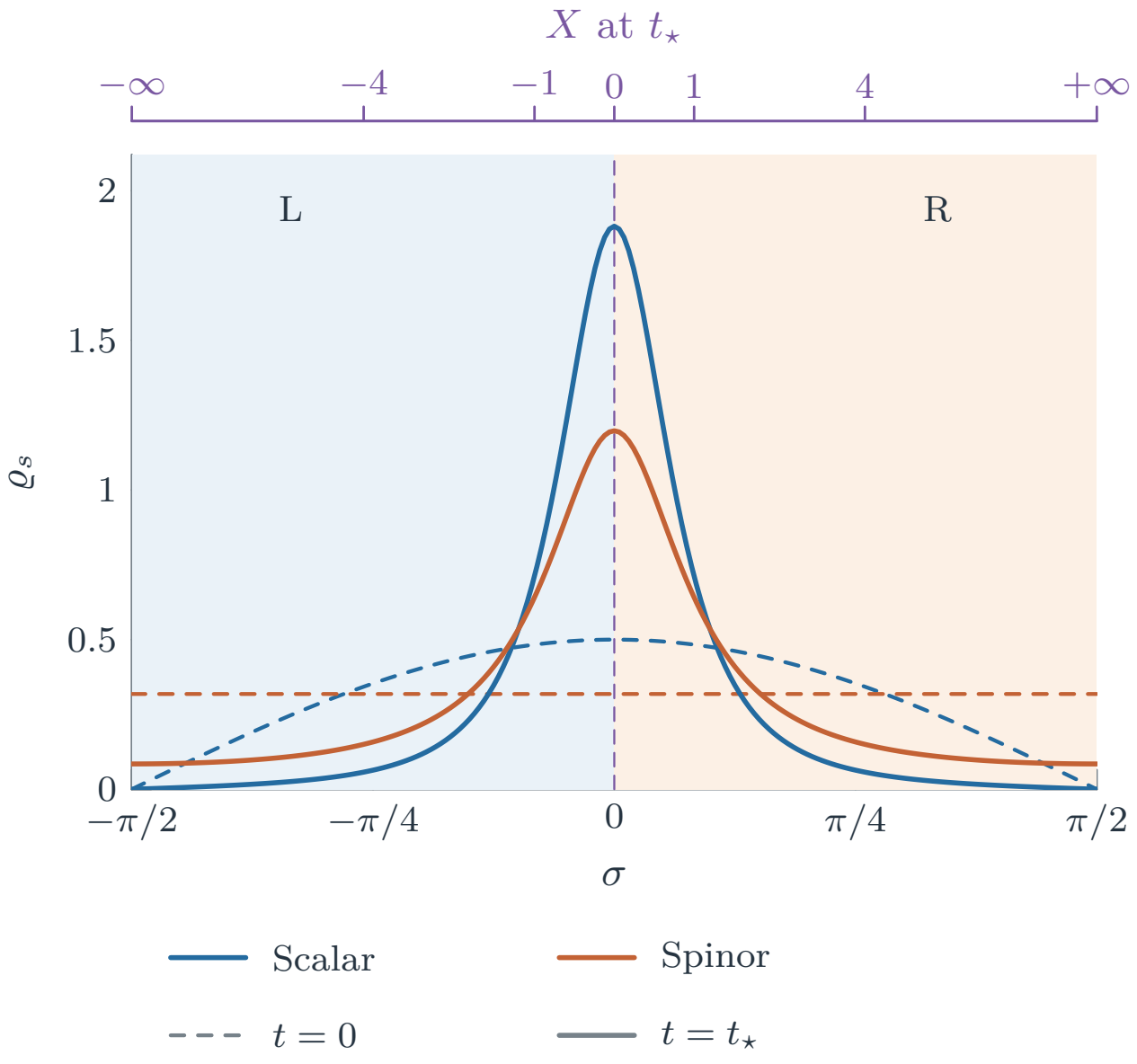

Consider the rescaled coordinate
\begin{equation}
X=\cosh(2\alpha t)\tan\sigma.
\label{eq:exactX}
\end{equation}
At each fixed $t$, this coordinate relabels the entire reference
slice: $X<0$ and $X>0$ are its left and right exterior halves,
$X=0$ is the bifurcation point, and $X\to\pm\infty$ approaches
the two conformal boundaries. Thus $X$ is a time-dependent
rescaling of global spatial position. Its secondary ruler in
Fig.~\ref{fig:spatial-norm-profiles} is shown at $t=t_\star$.
In this coordinate, the explicit time dependence disappears from both normalized distributions,
\begin{align}
\varrho_{\mathrm S}\, d\sigma
&=p_{\mathrm S}(X)\, d X,
&p_{\mathrm S}(X)
&=B_{\mathrm S}(1+X^2)^{-k-1},
\nonumber\\[2pt]
\varrho_{\mathrm F}\, d\sigma
&=p_{\mathrm F}(X)\, d X,
&p_{\mathrm F}(X)
&=B_{\mathrm F}(1+X^2)^{-k-1/2}.
\label{eq:matchedspatiallaws}
\end{align}
These relations hold exactly for every finite $t$ on the fixed reference slice $\tau=0$. The variable $X$ is a rescaled spatial coordinate, not a momentum variable. At $k=\tfrac12$, the transformed spinor density is $p_{\mathrm F}(X)=1/[\pi(1+X^2)]$: including the Jacobian gives a nonuniform density with respect to $dX$, even though the initial density with respect to $d\sigma$ is flat.

Figure~\ref{fig:spatial-norm-profiles} compares the resulting
profiles for the BF-bound scalar and massless spinor at
$k=\tfrac12$. At each displayed boost parameter, the two
fields share the same Krylov complexity through
Eq.~\eqref{eq:complexityenergy}, while their spatial norm
densities differ.

As $|X|\to\infty$, the distributions have different asymptotic tails,
\begin{equation}
p_{\mathrm S}(X)\sim B_{\mathrm S}|X|^{-2k-2},
\qquad
p_{\mathrm F}(X)\sim B_{\mathrm F}|X|^{-2k-1}.
\end{equation}
Thus, at the same representation weight, the spinor distribution has a heavier spatial tail than the scalar distribution.

This difference can be quantified through the absolute moments of $X$, defined by
\begin{equation}
\langle |X|^q\rangle_s
=\int_{-\infty}^{\infty}
|X|^q p_s(X)\, d X,
\label{eq:momentdefinition}
\end{equation}
where $q\geq 0$. Evaluating these integrals gives
\begin{align}
\langle|X|^q\rangle_{\mathrm S}
&=\frac{
\mathrm{B}\bigl((q+1)/2,k+1/2-q/2\bigr)}
{\mathrm{B}(1/2,k+1/2)},
&q&<2k+1,
\nonumber\\[4pt]
\langle|X|^q\rangle_{\mathrm F}
&=\frac{
\mathrm{B}\bigl((q+1)/2,k-q/2\bigr)}
{\mathrm{B}(1/2,k)},
&q&<2k,
\label{eq:spatialmoments}
\end{align}
where $\mathrm{B}(a,b)=\Gamma(a)\Gamma(b)/\Gamma(a+b)$ is the Euler beta function.

The scalar moments therefore converge for $q<2k+1$, while the spinor moments converge only for $q<2k$. At each threshold, the corresponding moment diverges logarithmically, with power-law divergence above the threshold. These different convergence bounds quantify the heavier spinor tail and demonstrate that identical energy-mode probabilities do not uniquely determine spatial localization. Rather, the spatial profile also depends on how the abstract Krylov-chain states are realized by the bulk fields.


\subsection{Radial quantiles and mean localization}
\label{sec:spatial:quantiles}

Let $p\in(0,1)$ denote the fraction of the spatial norm enclosed by a symmetric interval. For each field, we define the rescaled quantile $X_p^s$ by
\begin{equation}
\int_{-X_p^s}^{X_p^s}p_s(X)\, d X=p,
\label{eq:quantiledef}
\end{equation}
where $p_s(X)$ is the normalized distribution obtained in Eq.~\eqref{eq:matchedspatiallaws}. These quantiles can be expressed in terms of the regularized incomplete beta function $I_z(a,b)$. Defining
\begin{equation}
\lambda_{\mathrm S}=k+\tfrac12,\qquad
\lambda_{\mathrm F}=k,
\label{eq:quantileparameters}
\end{equation}
we obtain
\begin{equation}
\begin{gathered}
I_{\zeta_p^s}\left(\tfrac12,\lambda_s\right)=p,
\\
\zeta_p^s=\frac{(X_p^s)^2}{1+(X_p^s)^2},\;\;\;\;\;{\rm or}\;\;\;
X_p^s=\sqrt{\frac{\zeta_p^s}{1-\zeta_p^s}}.
\end{gathered}
\label{eq:spatialquantiles}
\end{equation}
The corresponding quantile of $|\sigma|$ follows from $X=\cosh(2\alpha t)\tan\sigma$ and is given by
\begin{equation}
|\sigma_p^s|
=\arctan\left(\frac{X_p^s}{\cosh(2\alpha t)}\right).
\end{equation}

On the reference slice $\tau=0$, the radial coordinate in either exterior region is $r=r_h\sec\sigma$. At matched representation weight $k$, the Krylov complexity is
\begin{equation}
\CK=2k\sinh^2(\alpha t)
=k\bigl[\cosh(2\alpha t)-1\bigr].
\label{eq:complexity}
\end{equation}
Consequently, $\cosh(2\alpha t)=(\CK+k)/k$. Since $r$ increases monotonically with $|\sigma|$, the radial quantile corresponding to $X_p^s$ follows exactly as
\begin{equation}
r_p^s-r_h
=r_h\left[
\sqrt{1+\frac{k^2(X_p^s)^2}{(\CK+k)^2}}-1
\right].
\label{eq:exactradialquantile}
\end{equation}
This relation separates the dependence on the Krylov complexity from that on the field realization, which enters through the quantile $X_p^s$.

The scalar and spinor quantiles are strictly ordered. To establish this, consider the ratio of their normalized spatial densities,
\begin{equation}
\frac{p_{\mathrm F}(X)}{p_{\mathrm S}(X)}
=\frac{\Gamma(k+\tfrac12)^2}
{\Gamma(k)\Gamma(k+1)}\sqrt{1+X^2}.
\label{eq:densityratio}
\end{equation}
Strict log-convexity of the gamma function implies
\begin{equation}
\Gamma(k+\tfrac12)^2
<\Gamma(k)\Gamma(k+1),
\qquad k>0.
\end{equation}
Thus, the ratio in Eq.~\eqref{eq:densityratio} increases strictly with $|X|$, starting below unity and crossing unity exactly once. The spinor density is therefore smaller near the origin and larger in the tails. Since both distributions are normalized and symmetric, their enclosed probabilities satisfy
\begin{equation}
F_{\mathrm F}(x)<F_{\mathrm S}(x),
\qquad x>0,
\label{eq:CDFordering}
\end{equation}
where
\begin{equation}
F_s(x)=\int_{-x}^{x}p_s(X)\, d X.
\end{equation}
It follows that
\begin{equation}
X_p^{\mathrm F}>X_p^{\mathrm S},
\qquad k>0,\quad 0<p<1.
\label{eq:quantileordering}
\end{equation}
Because the radial offset in Eq.~\eqref{eq:exactradialquantile} increases strictly with $X_p^s$, we likewise obtain
\begin{equation}
r_p^{\mathrm F}-r_h>r_p^{\mathrm S}-r_h.
\label{eq:radialordering}
\end{equation}
Hence, at matched Krylov-chain weight, every fixed spinor radial quantile lies farther from the horizon than its scalar counterpart.

This ordering illustrates that the Krylov data alone do not determine spatial localization. Although the chain fixes $\CK$, the radial quantiles also depend on the field-specific distributions. In fact, this first-order stochastic ordering also implies $\langle r\rangle_{\mathrm F}>\langle r\rangle_{\mathrm S}$ whenever both means are finite: $r_h\sqrt{1+X^2/\cosh^2(2\alpha t)}$ is strictly increasing in $|X|$. Existence and asymptotic expansion of those means nevertheless require separate tail estimates. In particular, the scalar mean radial offset is finite for every $k>0$, whereas the spinor mean is finite only for $k>\tfrac12$. For $0<k\leq\tfrac12$, the spinor mean diverges even though every fixed spinor quantile remains finite and lies farther from the horizon than the corresponding scalar quantile.

For fixed $p$ and $k$, the exact relation~\eqref{eq:exactradialquantile} also yields a simple large-complexity expansion,
\begin{equation}
r_p^s-r_h
=\frac{r_h k^2(X_p^s)^2}{2(\CK+k)^2}
+O\left((\CK+k)^{-4}\right).
\label{eq:radialasymptotic}
\end{equation}
Thus, the radial offset of any fixed quantile decays inversely with the square of the complexity. The inverse-square exponent is compatible with the logarithmic depth--radius relation in the continuum comparison of Ref.~\cite{Jeong:2026iac}. Here it is derived for a specified norm quantile and reference slice, which are additional choices. Equation~\eqref{eq:exactradialquantile} provides an exact finite-complexity relation, with the leading coefficient determined by the representation weight and the field-dependent quantile.

For the exactly linear chain, $k=1/2$, the contrast is explicit:
\begin{align}
p_{\mathrm S}(X)&=\frac{1}{2(1+X^2)^{3/2}},&
p_{\mathrm F}(X)&=\frac{1}{\pi(1+X^2)},\nonumber\\
X_p^{\mathrm S}&=\frac{p}{\sqrt{1-p^2}},&
X_p^{\mathrm F}&=\tan\!\left(\frac{\pi p}{2}\right).
\label{eq:linear_pair_example}
\end{align}
The spinor law is Cauchy. At $p=1/2$, the two central quantiles
are $1/\sqrt3$ and $1$; hence the leading spinor median radial
offset is three times the scalar value. Both fields have the same
$b_n=\alpha n$ and the same complete chain evolution.

The radial quantile characterizes the location enclosing a prescribed fraction of the spatial norm, whereas the proper distance and mean radial offset probe different aspects of localization. In particular, the proper distance measures geometric separation from the bifurcation point. Along the reference slice, the proper distance of the $p$-quantile is
\begin{equation}
d_p^s
=\ell\,\arsinh\left(
\frac{X_p^s}{\cosh(2\alpha t)}
\right)
\sim\frac{\ell kX_p^s}{\CK+k},
\label{eq:properdistance}
\end{equation}
where the asymptotic relation holds at large complexity for fixed $p$ and $k$. The proper distance therefore decays inversely with complexity, in contrast to the inverse-square scaling of the radial offset. The apparent localization exponent thus depends on the geometric measure used.

We next consider the mean radial offset, defined by
\begin{equation}
\frac{\langle r\rangle_s-r_h}{r_h}
=\int_{-\infty}^{\infty}p_s(X)
\left[
\sqrt{1+\frac{X^2}{\cosh^2(2\alpha t)}}-1
\right] d X,
\label{eq:radialmeanintegral}
\end{equation}
Unlike fixed quantiles, this mean is sensitive to the asymptotic tails and may diverge even when every quantile is finite.

For the scalar, the mean radial offset is finite for all $k>0$. Its large-complexity behavior is
\begin{equation}
\frac{\langle r\rangle_{\mathrm S}-r_h}{r_h}
\sim
\begin{cases}
\displaystyle
\frac{1}{2(2k-1)\cosh^2(2\alpha t)},
& k>\tfrac12,\\[8pt]
\displaystyle
\frac{\log\cosh(2\alpha t)}
{2\cosh^2(2\alpha t)},
& k=\tfrac12,\\[8pt]
\displaystyle
A_{\mathrm S}(k)\cosh^{-(2k+1)}(2\alpha t),
& 0<k<\tfrac12,
\end{cases}
\label{eq:radialmeanthreshold}
\end{equation}
where
\begin{equation}
A_{\mathrm S}(k)
=\frac{B_{\mathrm S}}{2k+1}
\mathrm{B}\left(\tfrac12-k,k\right).
\end{equation}
For $k>\tfrac12$, the leading behavior is governed by the finite second moment of the rescaled position. At $k=\tfrac12$, the divergence of that moment produces a logarithmic correction, while for $0<k<\tfrac12$, the leading scaling is controlled by the tail.

The spinor mean exhibits a similar transition, but at a different representation weight. For $k>\tfrac12$, its large-complexity behavior is
\begin{equation}
\frac{\langle r\rangle_{\mathrm F}-r_h}{r_h}
\sim
\begin{cases}
\displaystyle
\frac{1}{4(k-1)\cosh^2(2\alpha t)},
& k>1,\\[8pt]
\displaystyle
\frac{\log\cosh(2\alpha t)}
{2\cosh^2(2\alpha t)},
& k=1,\\[8pt]
\displaystyle
A_{\mathrm F}(k)\cosh^{-2k}(2\alpha t),
& \tfrac12<k<1,
\end{cases}
\label{eq:spinormeanexplicit}
\end{equation}
where
\begin{equation}
A_{\mathrm F}(k)
=\frac{B_{\mathrm F}}{2k}
\mathrm{B}\left(1-k,k-\tfrac12\right).
\end{equation}
For $0<k\leq\tfrac12$, the spinor mean radial offset diverges at every finite $t$. The different asymptotic regimes follow from the large-$X$ behavior of the corresponding distributions and can be obtained by expanding the integrand when the relevant moments converge, or by extracting the tail contribution when they do not.

The divergence of the mean radial offset does not imply a divergent mean proper distance. The latter remains finite for both distributions at every $k>0$, because the proper distance grows only logarithmically with $|X|$, whereas both distributions have integrable power-law tails.

Every fixed radial quantile approaches the bifurcation point, and
its proper distance from that point tends to zero as the boost-orbit
parameter grows. Mean radial offsets do so only when they are
finite. These statements compare an isometry-generated family on a
fixed global-time slice; they do not themselves describe a timelike
trajectory or a probability flux through the future horizon.
The shared inverse-square radial-quantile scaling coexists with
field-dependent coefficients, moment thresholds, and mean-offset
asymptotics. Consequently, localization depends both on the
geometric measure and on the spatial profile supplied by the bulk
field realization.



\section{Complexity growth and local Noether-charge profiles}
\label{sec:momentum}
\label{sec:observables}

Section~\ref{sec:spatial} showed that identical Krylov evolution
can produce different spatial norm profiles for scalar and spinor
fields. We now study the Noether charge whose
expectation value determines the complexity growth rate.Relations between complexity
growth, isometry generators, and proper radial momentum have been
explored in Refs.~\cite{Caputa:2024sux,He:2024pox,Li:2025fqz,
Li:2026pdh,Conti:2026dsx}. In our construction, the common
representation gives the two fields the same integrated Noether
charge. Their local charge densities, however, have different
spatial distributions. Remarkably, the spinor norm is less
concentrated than the scalar norm, whereas the spinor charge is
more concentrated than the scalar charge. We establish this
reversal for every $k>0$ and determine its consequences for
charge-weighted spatial averages.

\subsection{The signed charge and the growth identity}
\label{sec:momentum:charge}

We use the normalized packets of Eq.~\eqref{eq:packetsum}, impose
the invariant reflecting boundary conditions, and evaluate the
charge on the complete reference slice $\Sigma_0$ at $\tau=0$.
The relevant Killing vector is
\begin{equation}
 J=\cos\tau\cos\sigma\,\partial_\sigma
   -\sin\tau\sin\sigma\,\partial_\tau .
 \label{eq:V:killing}
\end{equation}
On $\Sigma_0$, it reduces to $\partial_\rho$, where
$\rho=\operatorname{arsinh}(\tan\sigma)$ and $\ell\rho$ is the
signed proper distance from the bifurcation point. We orient
the momentum toward increasing $\rho$ throughout the strip.
The corresponding dimensionless charge is
\begin{equation}
 P_\rho^s(t)=-\int_{-\pi/2}^{\pi/2}\!
 \cos\sigma\,T^s_{\tau\sigma}(0,\sigma;t)\,d\sigma .
 \label{eq:V:charge}
\end{equation}
Here $T^{\mathrm S}$ and $T^{\mathrm F}$ are, respectively, the
minimal scalar Hilbert tensor and the Dirac
Hilbert--Belinfante tensor. They are evaluated with the
one-particle normalization of Sec.~\ref{sec:global}, with the
vacuum contribution subtracted. The momentum conjugate to the
proper distance $\ell\rho$ is $P_\rho^s/\ell$. Since $\rho$
is signed across the full strip, the inward radial directions
in the two exteriors have opposite signs. Equation
\eqref{eq:V:charge} uses a single orientation on the entire slice.

The stress-tensor integral represents $-i\mathscr L_J$ on the
one-particle spaces, where $\mathscr L_J$ is the ordinary Lie
derivative for the scalar and its spinorial lift for the Dirac
field. The endpoint terms vanish on $\Sigma_0$ for every
$k>0$, including the alternate scalar branch and the BF
endpoint. Pulling this generator back through either unitary
mode map $\cU_s$ gives
\begin{align}
 \cU_s^{-1}(-i\mathscr L_J)\cU_s
   &=\widehat P_\rho=\tfrac{i}{2}(L_+-L_-),
   \label{eq:V:chargegenerator}\\
 \frac{d\CK}{dt}
   =i\langle[K,\widehat N]\rangle
   &=-2\alpha\langle\widehat P_\rho\rangle .
   \label{eq:V:growthmomentum}
\end{align}
The second identity follows from
$[L_0,L_\pm]=\pm L_\pm$, together with
$K=\alpha(L_++L_-)$ and $\widehat N=L_0-k$.
It is therefore a representation identity, valid on the common
invariant domain for states for which the relevant expectation
values and time derivative exist. Its field-theoretic content
is that both stress tensors realize the same generator.
Appendix~\ref{app:momentum} establishes this identification
and treats the boundary terms.

For the boosted seed of Eq.~\eqref{eq:psin}, direct evaluation
of either stress tensor gives
\begin{align}
 P_\rho^{\mathrm S}(t)=P_\rho^{\mathrm F}(t)
   &=-k\sinh(2\alpha t),\label{eq:V:equalcharges}\\
 \CK(t)&=k[\cosh(2\alpha t)-1].
 \label{eq:V:chainexpectations}
\end{align}
Thus, for $t>0$, the charge is negative and the complexity
grows. These signs follow from the evolution convention
$e^{-iKt}$ and our choice of orientation for $\rho$.

The parameter $t$ labels different packets. At fixed $t$,
the complete Killing charge is conserved as the global
evaluation slice $\tau$ is varied. Away from $\Sigma_0$,
its expression includes the temporal component of $J$ and,
when required, a scalar boundary contribution. Conservation
under changes of $\tau$ does not imply constancy along the
family of packets labeled by $t$.

\subsection{Opposite concentration orderings for norm and charge}
\label{sec:momentum:profiles}

We now determine how the common integrated charge is
distributed across the reference slice. As in
Sec.~\ref{sec:spatial}, define
\begin{equation}
 C=\cosh(2\alpha t),\qquad X=C\tan\sigma.
\end{equation}
The normalized spatial norm densities are
\begin{equation}
 \begin{aligned}
 p_{\mathrm S}(X)&=B_{\mathrm S}(1+X^2)^{-k-1},\\
 p_{\mathrm F}(X)&=B_{\mathrm F}(1+X^2)^{-k-1/2},
 \end{aligned}
\end{equation}
with normalization constants given in
Eq.~\eqref{eq:spatialnormalizations}. Their cumulative
distributions, derived in Sec.~\ref{sec:spatial}, obey
\begin{equation}
 F_{\mathrm F}(x)<F_{\mathrm S}(x),
 \qquad k>0,\quad x>0.
 \label{eq:V:normordering}
\end{equation}
Thus every finite symmetric interval contains a smaller
fraction of the spinor norm than of the scalar norm.

For $t\ne0$, define $q_s(X)\,dX$ as the fraction of the
total signed charge contained in the corresponding spatial
interval:
\begin{equation}
 P_\rho^s q_s(X)\,dX
 =-\cos\sigma\,T^s_{\tau\sigma}\,d\sigma .
\end{equation}
Evaluating the scalar and spinor stress tensors gives
\begin{align}
 q_{\mathrm S}(X)&=p_{\mathrm S}(X),\nonumber\\
 q_{\mathrm F}(X)&=\frac{k+\tfrac12}{k}\,
 \frac{p_{\mathrm F}(X)}{1+X^2}.
 \label{eq:V:chargeprofiles}
\end{align}
In particular, the normalized spinor charge density is
\begin{equation}
 q_{\mathrm F}(X)=
 \frac{\Gamma(k+\tfrac32)}
      {\sqrt\pi\,\Gamma(k+1)}
 (1+X^2)^{-k-\frac32}.
 \label{eq:V:spinorchargeexplicit}
\end{equation}
Its normalization follows from
\begin{equation}
 \int_{\mathbb R}
 \frac{p_{\mathrm F}(X)}{1+X^2}\,dX
 =\frac{k}{k+\tfrac12}.
\end{equation}
For these packets, each local charge density has the same
sign as the total charge. Hence both $q_s$ are positive
and normalized to one. They describe the spatial
distribution of charge, not a probability distribution over
momentum eigenvalues. At $t=0$, both the local and total
charges vanish; only the normalized profiles have a
continuous limiting definition.

To compare the charge distributions, define the fractions
contained in the symmetric interval $[-x,x]$:
\begin{equation}
 Q_s(x)=\int_{-x}^{x}q_s(X)\,dX.
\end{equation}
With $\zeta_x=x^2/(1+x^2)$, direct integration gives
\begin{equation}
 Q_{\mathrm S}(x)=I_{\zeta_x}
 \left(\tfrac12,k+\tfrac12\right),
 \qquad
 Q_{\mathrm F}(x)=I_{\zeta_x}
 \left(\tfrac12,k+1\right),
 \label{eq:V:chargecumulative}
\end{equation}
where $I_\zeta$ is the regularized incomplete beta function
used in Sec.~\ref{sec:spatial:quantiles}. Since
$q_{\mathrm S}=p_{\mathrm S}$, we have
$Q_{\mathrm S}=F_{\mathrm S}$. The complete ordering is
therefore
\begin{equation}
 \begin{gathered}
 F_{\mathrm F}(x)<F_{\mathrm S}(x)
 =Q_{\mathrm S}(x)<Q_{\mathrm F}(x),\\
 k>0,\qquad 0<x<\infty.
 \end{gathered}
 \label{eq:V:strictordering}
\end{equation}

The new inequality, $Q_{\mathrm F}>Q_{\mathrm S}$, follows
from the ratio
\begin{equation}
 \frac{q_{\mathrm F}(X)}{q_{\mathrm S}(X)}
 \propto (1+X^2)^{-1/2}.
\end{equation}
This ratio decreases strictly with $|X|$. Because both
densities are even and normalized, the ratio starts above
one at the origin and crosses one exactly once. The spinor
charge distribution consequently places a larger fraction
of its total charge inside every finite symmetric interval.
This is the opposite of the norm ordering in
Eq.~\eqref{eq:V:normordering}. Since the coordinate maps
between $X$, $\sigma$, and $\rho$ are monotonic, the same
ordering holds for symmetric intervals in $\sigma$ and
in the signed proper distance $\rho$ on $\Sigma_0$.

At the exactly linear-chain point $k=\tfrac12$, the interval
$|X|\le1$ contains $1/\sqrt2$ of the scalar norm and charge.
For the spinor, it contains $1/2$ of the norm but
$1/2+1/\pi$ of the charge. More generally, an interval
containing any fixed fraction of the spinor charge is
narrower than the corresponding scalar interval, whereas
the norm quantiles obey the opposite ordering. Thus,
identical complexity growth and identical integrated
charge do not determine the local spatial distribution
of either norm or charge.

\subsection{Charge tails and charge-weighted radial means}
\label{sec:momentum:means}

The additional factor in the spinor profile
\eqref{eq:V:chargeprofiles} also changes the convergence
of its spatial moments. The scalar charge density is
identical to the scalar norm density, whereas the spinor
charge density decays as $|X|^{-2k-3}$. Its second moment
is therefore finite for every $k>0$:
\begin{equation}
 \int_{\mathbb R}X^2q_{\mathrm F}(X)\,dX
 =\frac{1}{2k},
 \qquad k>0.
 \label{eq:V:chargevariance}
\end{equation}
By contrast, the scalar charge has the same second-moment
convergence condition as the scalar norm: its second
moment is $1/(2k-1)$ for $k>\tfrac12$ and diverges for
$0<k\le\tfrac12$. These are moments of position weighted
by the normalized charge density. The beta-function
integrals and convergence conditions are given in
Appendix~\ref{app:momentum:moments}.

We define the charge-weighted mean radial offset on
$\Sigma_0$ by
\begin{equation}
 \begin{gathered}
 \frac{\langle r\rangle_{q,s}-r_h}{r_h}
 =\int_{\mathbb R}q_s(X)
 \left[\sqrt{1+\frac{X^2}{C^2}}-1\right]dX,\\
 C=\frac{\CK+k}{k}.
 \end{gathered}
 \label{eq:V:chargemean}
\end{equation}
Both charge-weighted means are finite for every finite
$t\ne0$ and every $k>0$. For the scalar, this mean is
exactly the norm-weighted mean already obtained in
Sec.~\ref{sec:spatial:quantiles}; its convergence and
asymptotic behavior are therefore given by
Eq.~\eqref{eq:radialmeanthreshold}.

The spinor result is different. Its finite second moment
in Eq.~\eqref{eq:V:chargevariance} gives, at fixed $k>0$,
\begin{equation}
 \begin{gathered}
 \frac{\langle r\rangle_{q,\mathrm F}-r_h}{r_h}
 \sim\frac{1}{4kC^2}
 =\frac{k}{4(\CK+k)^2},\\
 C\to\infty,\qquad k>0.
 \end{gathered}
 \label{eq:V:chargemeanasymptotic}
\end{equation}
To obtain this limit, note that
\begin{equation}
 C^2\left(\sqrt{1+\frac{X^2}{C^2}}-1\right)
 \longrightarrow \frac{X^2}{2},
\end{equation}
and, for all $C>0$,
\begin{equation}
 0\le C^2\left(\sqrt{1+\frac{X^2}{C^2}}-1\right)
 \le\frac{X^2}{2}.
\end{equation}
The right-hand side is integrable with respect to
$q_{\mathrm F}$ because its second moment is finite.
Dominated convergence then gives the coefficient
$1/(4k)$ in Eq.~\eqref{eq:V:chargemeanasymptotic}, without
requiring higher moments that may diverge.

At the BF/massless point $k=\tfrac12$, the distinction is
particularly clear. The spinor norm-weighted mean radius
diverges at every finite boost parameter, as shown in
Sec.~\ref{sec:spatial:quantiles}. Its charge-weighted mean
is nevertheless finite, with an offset that decays as
$1/(2C^2)$. The scalar charge and norm means coincide;
their offset instead behaves as $\log C/(2C^2)$.
Thus, even when the complete Krylov evolution and the
integrated Noether charge agree, the local charge density
can have different moment-convergence properties and
different asymptotic spatial averages from the norm density.

These results apply to the specified stress tensors,
coherent packet family, and common reference slice.
The charge fractions need not be positive for arbitrary
superpositions, and local profiles can change under
stress-tensor improvements. The field-independent result
is the equality of the integrated charges, expressed by
the representation identity. The reversed concentration
ordering and the finite spinor charge-weighted mean are
additional, field-dependent properties of the local
Noether-charge densities.


\section{Discussion and conclusion}
\label{sec:discussion}

We have established an exact correspondence between thermal matter
response in fixed AdS$_2$ and conformal Krylov dynamics. For scalar
and neutral, charge-conjugation-symmetric spinor probes with the
same conformal weight $k>0$, the respective KMS conversions give
the same normalized symmetric spectral measure,
\begin{equation}
    \rho_{{\mathrm W},k}^{\mathrm S}(\omega)
    =\rho_{{\mathrm W},k}^{\mathrm F}(\omega)
    =\rho_{{\mathrm K},k}(\omega)
    =\rho_k(\omega).
\end{equation}
Here $\rho_{{\mathrm K},k}\equiv\rho_k$ denotes the normalized
spectral density of the abstract Krylov chain.

This equality fixes the Lanczos coefficients,
$b_n=\alpha\sqrt{n(n+2k-1)}$, and determines the full Krylov
evolution exactly. We have also constructed unitary maps between
the Krylov chain and the one-particle spaces of both bulk fields.
Under these maps, the chain Hamiltonian becomes the AdS$_2$ boost
generator, while the Krylov number operator becomes the
dimensionless global energy above the lowest mode:
\begin{equation}
    \cU_s K\cU_s^{-1}=H_B^s,
    \qquad
    \cU_s\widehat N\cU_s^{-1}=L_0^s-k.
\end{equation}
Together with the spectral maps, these relations identify the
thermal cyclic evolution with the bulk boost evolution. In this
sense, Krylov depth measures the excitation above the seed in the
global-energy basis.

The construction combines thermal response, AdS$_2$ geometry,
and representation theory. It builds on earlier results for
scalar propagators~\cite{Aguilar-Gutierrez:2025kmw}, the
BF-bound scalar response~\cite{Alishahiha:2026bux}, the scalar
representation dictionary~\cite{Jeong:2026iac}, and the relation
between scalar spread complexity and global energy
~\cite{Li:2026pdh}. Our contribution is to establish the
corresponding general-weight scalar--spinor pairing, construct
the operator--chain--bulk maps explicitly, and use them to
compare local bulk observables.

The common Krylov chain does not determine the bulk field.
The scalar mass is related to the weight by
$m_{\mathrm S}^2\ell^2=k(k-1)$, while the same chain also has
a spinor realization. In particular, at $k=\tfrac12$ the
exactly linear chain, $b_n=\alpha n$, describes both a
BF-bound scalar and a massless spinor. Thus, even the full
Lanczos sequence does not uniquely identify the bulk matter
content. Likewise, the exponential growth of complexity in
this free-probe setting is not, by itself, evidence for
microscopic many-body chaos or gravitational backreaction.

At matched weight, the scalar and spinor have the same Krylov
amplitudes, global-energy probabilities, and complexity. They
also have the same signed integrated Noether charge,
whose value determines the complexity-growth rate
through Eq.~\eqref{eq:V:growthmomentum}. These agreements,
however, do not extend to all local observables. The spatial
norm profiles have different tails and different moment
convergence conditions. In particular, the spinor norm is
less concentrated near the center than the scalar norm.
Although fixed radial quantiles approach the bifurcation
point with offsets proportional to $(\CK+k)^{-2}$ at large
complexity, the mean radial offsets have different
asymptotic behavior. The scalar--spinor difference
occurs even when all complex mode coefficients agree. More
generally, changing their relative phases can change local
profiles without changing the occupation probabilities.

The local charge profiles show an even sharper difference.
Every finite central interval contains a smaller fraction of
the spinor norm but a larger fraction of the spinor charge
than of the corresponding scalar quantities. The spinor
charge has a finite second moment for every $k>0$, and its
charge-weighted mean radial offset behaves as
\begin{equation}
    \frac{\langle r\rangle_{q,\mathrm F}-r_h}{r_h}
    \sim \frac{k}{4(\CK+k)^2}.
\end{equation}
At the BF-bound/massless point, this mean remains finite even
though the spinor norm-weighted mean radius diverges. The
scalar charge and norm profiles coincide, and their mean
radial offset instead contains a logarithmic correction.
Thus, neither the common Krylov chain nor the integrated
charge determines the local distribution or the convergence
of its spatial averages. These conclusions apply to the
specified stress tensors and coherent packets on the common
reference slice; the signed charge on the full slice should
not be interpreted as inward radial momentum in both
exteriors.

Our results concern free probes on a fixed AdS$_2$ background
with specified invariant boundary conditions. Mixed or
double-trace boundary conditions can change the normalized
spectral measure and hence the Krylov chain. Charged or
otherwise asymmetric channels also require separate study
when their midpoint measures are not even. Moreover, an
AdS$_2$ infrared description of a larger black-hole geometry
does not determine its ultraviolet spectral data. An
important next step is to investigate whether the scalar--spinor
correspondence persists beyond the probe limit, particularly
in JT gravity coupled to matter, where both fields interact
with the same boundary reparametrization mode.


\section*{Acknowledgments}
We would like to thank Mohammad Reza Tanhayi for useful discussions.
M.~A. acknowledges the financial support provided by Metasan (Tadbir Garan Kimia Pishtaz Co.) under Research Grant No.~TKP-GRANT~M260601.
The authors also acknowledge the use of ChatGPT (OpenAI) as an editorial assistant to improve the clarity and presentation of the manuscript. In addition, ChatGPT was used to assist in generating the LaTeX code for the TikZ figures~\ref{fig:global-boost-geometry} and~\ref{fig:spatial-norm-profiles}.


\appendix


\section{Scalar and Dirac responses in AdS$_2$}
\label{app:bulkresponses}

We collect the source--response relations and spectral
normalizations used in Sec.~\ref{sec:thermal:setup}. We follow the standard
holographic response prescription of
Refs.~\cite{Son:2002sd,Faulkner:2009wj}, retaining the details needed to
compare the scalar and spinor spectral measures. Local contact terms
are scheme-dependent and do not affect the absorptive spectra.

\subsection{Scalar response and the BF bound}
\label{app:scalar}

Consider the scalar action
\begin{equation}
 S=-\frac{\mathcal A}{2}\int d^2x\sqrt{-g}
 \left[(\nabla\Phi)^2+m_{\rm S}^2\Phi^2\right],
 \qquad \mathcal A>0,
 \label{eq:scalaractionapp}
\end{equation}
with $m_{\rm S}^2\ell^2=k(k-1)$. For
$\Phi=e^{-izt_B}\phi_z(r)$, define
$R=r/r_h$ and $\Omega_z=z/(2\alpha)$. The radial equation is
\begin{equation}
 (R^2-1)\phi_z''+2R\phi_z'
 +\left[\frac{\Omega_z^2}{R^2-1}-k(k-1)\right]\phi_z=0.
 \label{eq:scalarradial}
\end{equation}
The solution ingoing at the future horizon and analytic for
$\operatorname{Im}z>0$ is~\cite{Son:2002sd,Faulkner:2009wj}
\begin{align}
 \phi_z(R)=\frac{1}{\Gamma(1-i\Omega_z)}
 &\left(\frac{R+1}{R-1}\right)^{i\Omega_z/2}
 \label{eq:ingoingscalar}\\
 &\times{}_2F_1\left(1-k,k;1-i\Omega_z;\frac{1-R}{2}\right).
\nonumber
\end{align}
At large $r$, write
\begin{equation}
 \phi_z(r)=J_k(z)r^{k-1}
 +V_k(z)r^{-k}+\cdots .
 \label{eq:falloffs}
\end{equation}
For $k>1/2$, $J_k$ is the standard source; for
$0<k<1/2$, it denotes the alternate-quantization source after
the boundary Legendre transform. The source-free branch has falloff
$r^{-k}$ in either case. Applying the hypergeometric connection
formula gives
\begin{align}
 J_k(z)&=(2r_h)^{1-k}
 \frac{\Gamma(2k-1)}
 {\Gamma(k)\Gamma(k-i\Omega_z)},\\
 V_k(z)&=(2r_h)^k
 \frac{\Gamma(1-2k)}
 {\Gamma(1-k)\Gamma(1-k-i\Omega_z)}.
\end{align}
Consequently,
\begin{align}
 &\frac{V_k(z)}{J_k(z)}
 =\left(\frac{r_h}{2}\right)^{2k-1}
 \frac{\Gamma(\frac12-k)}{\Gamma(k-\frac12)}
 \mathcal R_k(z),
 \nonumber\\
 &\mathcal R_k(z)=
 \frac{\Gamma(k-i\Omega_z)}
 {\Gamma(1-k-i\Omega_z)}.
 \label{eq:scalarratioapp}
\end{align}

After holographic renormalization, the nonlocal part of the
retarded response is proportional to this ratio. With
$H_{\rm src}=-J\mathcal O$ and
$\chi^R(t_B)=-i\theta(t_B)
\langle[\mathcal O(t_B),\mathcal O(0)]\rangle$, our convention is
\begin{equation}
 \begin{aligned}
 \chi_k^R(z)=
 &-\frac{\mathcal A}{\ell^2}(2k-1)
 \left(\frac{r_h}{2}\right)^{2k-1}
 \frac{\Gamma(\frac12-k)}{\Gamma(k-\frac12)}
  \mathcal R_k(z)\\
 &+P_{\rm S}(z^2),
 \end{aligned}
 \label{eq:chiunren}
\end{equation}
where $P_{\rm S}$ is a real local polynomial. At exceptional
weights, resonant asymptotic orders produce logarithms; the
renormalized answer is obtained by combining the terms and
subtracting local divergences before taking the limit.

For real $\omega$, the gamma-function reflection identity gives
\begin{align}
 \mathcal R_k(\omega)=&
 \frac{|\Gamma(k+i\Omega)|^2}{\pi}
 \left[\sin(\pi k)\cosh(\pi\Omega)\right.\nonumber\\
 &\;\;\;\;\;\;\;\left. +i\cos(\pi k)\sinh(\pi\Omega)\right],
 \quad \Omega=\frac{\omega}{2\alpha}.
 \label{eq:reflection}
\end{align}
The resulting scalar spectral density, in the normalization of
Eq.~\eqref{eq:bulkcomm}, has coefficient
\begin{equation}
 D_{\rm S}=
 \frac{2\mathcal A}{\pi\ell^2}
 \left(\frac{r_h}{2}\right)^{2k-1}
 \frac{1}{\Gamma(k-\frac12)^2},
 \qquad k\ne\frac12.
 \label{eq:scalarD}
\end{equation}
Its normalization can also be checked using the conserved radial
flux
$\mathcal J_r=\mathcal A f\,\operatorname{Im}
(\phi_\omega^*\partial_r\phi_\omega)$, which equates the ingoing
horizon flux to the boundary absorptive flux.

At the Breitenlohner--Freedman (BF) bound, $k=1/2$, the two
power-law falloffs coalesce and the boundary expansion becomes
\begin{equation}
 \phi_z(r)=r^{-1/2}
 \left[J_{\rm BF}(z)\log(r/\ell)+V_{\rm BF}(z)\right]+\cdots .
 \label{eq:BFfalloff}
\end{equation}
Combining the two branches at $k=1/2+\nu$ before taking
$\nu\to0$ gives
\begin{align}
 J_{\rm BF}(z)&=\sqrt{\frac{2r_h}{\pi}}\,
 \frac{1}{\Gamma(\frac12-i\Omega_z)},\\
 \frac{V_{\rm BF}(z)}{J_{\rm BF}(z)}
 -\frac{V_{\rm BF}(0)}{J_{\rm BF}(0)}
 &=-\psi\left(\frac12-i\Omega_z\right)
   +\psi\left(\frac12\right).
 \label{eq:BFratio}
\end{align}
Define $\bar J_\nu=\ell^\nu J_{1/2+\nu}$ and
$\bar V_\nu=\ell^{-\nu}V_{1/2+\nu}$. Then
$J_{\rm BF}=\lim_{\nu\to0}\nu(\bar J_\nu-\bar V_\nu)$.
Because the logarithmic source is proportional to this difference, the power-law response must be
rescaled by $(2\nu)^{-2}$ at fixed logarithmic source before
taking the limit. Holographic renormalization then yields
\begin{align}
 \chi_{1/2}^R(z)-\chi_{1/2}^R(0)
 &=\frac{\mathcal A}{\ell^2}
 \left[\psi\left(\frac12-i\Omega_z\right)
 -\psi\left(\frac12\right)\right],\\
 \rho_{\rm S}(\omega)
 &=\frac{\mathcal A}{2\ell^2}
 \tanh\left(\frac{\pi\omega}{2\alpha}\right).
 \label{eq:BFphysical}
\end{align}
Thus, in Eq.~\eqref{eq:bulkcomm},
$D_{\rm S,BF}=\mathcal A/(2\pi\ell^2)$, and the normalized
midpoint measure is
\begin{equation}
 \mathcal N^{\rm S}_{\beta,1/2}
 =\frac{\mathcal A\alpha}{2\ell^2},
 \qquad
 \rho_{1/2}(\omega)=
 \frac{1}{2\alpha}
 \operatorname{sech}\left(\frac{\pi\omega}{2\alpha}\right).
 \label{eq:BFmidpoint}
\end{equation}
Changing the reference scale in the logarithm affects only a local
contact term.

\subsection{Thermal Dirac response}
\label{app:spinorradial}

We use the physical spinor $v$ satisfying
$(\gamma^\mu\nabla_\mu-m_{\rm F})v=0$, with
$\gamma^0=\ii\sigma_1$, $\gamma^1=-\sigma_3$, in the static
frame $e^0=\sqrt f\,\dd t_B$, $e^1=\dd r/\sqrt f$. For
$\mu=m_{\rm F}\ell>0$, we take standard quantization with
$k=1/2+\mu$. Introduce the tortoise coordinate
\begin{equation}
 r_*=\frac{\ell^2}{2r_h}\log\frac{r-r_h}{r+r_h},
 \label{eq:tortoise}
\end{equation}
which runs from $r_*\to-\infty$ at the horizon to $r_*\to0$ at
the boundary, and set
\begin{align}
 &\xi=-2\alpha r_*>0,
 \qquad
 r=r_h\coth\xi,
 \nonumber\\
& \sqrt f=2\alpha\ell\,\operatorname{csch}\xi,
 \qquad
 \zeta=\frac{z}{2\alpha}.
 \label{eq:Diracradialvariables}
\end{align}
The variable $\xi$ is a rescaled tortoise coordinate chosen so that
the horizon lies at $\xi=\infty$ and the boundary at $\xi=0$; it
satisfies $e^{2\xi}=(r+r_h)/(r-r_h)$.

Separating the time dependence of the physical field as
\begin{equation}
 v(t_B,r)=\ee^{-\ii zt_B}
 \begin{pmatrix}v_{1,z}(\xi)\\v_{2,z}(\xi)\end{pmatrix},
 \label{eq:physical_radial_spinor}
\end{equation}
the radial components obey
\begin{align}
 v_{1,z}'&=\left(\tfrac12\coth\xi
 +\mu\operatorname{csch}\xi\right)v_{1,z}-\zeta v_{2,z},
 \nonumber\\
 v_{2,z}'&=\zeta v_{1,z}
 +\left(\tfrac12\coth\xi
 -\mu\operatorname{csch}\xi\right)v_{2,z}.
 \label{eq:Diracradialsystem}
\end{align}
The common $\tfrac12\coth\xi$ term is the spin-connection
contribution; it is absent for the scalar and is essential for
reproducing the correct boundary powers. In this frame the ingoing
solution has the asymptotic form
\begin{equation}
 \begin{pmatrix}v_{1,z}\\v_{2,z}\end{pmatrix}
 \sim \ee^{(1/2+\ii\zeta)\xi}
 \begin{pmatrix}1\\-\ii\end{pmatrix},
 \qquad \xi\to\infty,
 \label{eq:physical_radial_ingoing}
\end{equation}
up to an overall normalization. The real exponential prefactor is
fixed by the spin connection, while the phase specifies the ingoing
branch.

Solving the system with this condition gives
\begin{equation}
 \frac{V_r}{J_r}=
 \ii\left(\frac{r_h}{2}\right)^{2k-1}
 \frac{\Gamma(1-k)}{\Gamma(k)}
 \frac{\Gamma(k-\ii\zeta)}{\Gamma(1-k-\ii\zeta)}.
 \label{eq:Diracratio}
\end{equation}
Here $J_r$ multiplies the physical source falloff $r^{k-1}$ in
$v_{2,z}$, and $V_r$ multiplies the physical response falloff
$r^{-k}$ in $v_{1,z}$. The field equation also fixes subleading
terms sourced by each branch; these are separated when extracting the
two coefficients.

The boundary variational prescription therefore gives
\begin{equation}
 G_k^R(z)=
 -\ii c_F\left(\frac{r_h}{2}\right)^{2k-1}
 \frac{\Gamma(1-k)}{\Gamma(k)}
 \mathcal R_k(z)+P_{\rm F,loc}(z),
 \label{eq:fermionGR}
\end{equation}
where $c_F>0$ and $P_{\rm F,loc}$ denotes local terms.
Here $G_k^R$ is the fermionic retarded response $\chi^R_{k,F}$
used in Sec.~\ref{sec:thermal}. We choose contact counterterms
that are real on the real-frequency axis. In the neutral,
charge-conjugation-symmetric channel,
$G_k^R(-\omega)=-G_k^R(\omega)^*$ then requires the local
contribution to be odd. These terms therefore do not affect
the absorptive spectrum.  Using
Eq.~\eqref{eq:reflection}, the spectral coefficient in
Eq.~\eqref{eq:bulkcomm} is
\begin{equation}
 D_{\rm F}=
 \frac{c_F}{\pi\Gamma(k)^2}
 \left(\frac{r_h}{2}\right)^{2k-1}.
 \label{eq:fermionD}
\end{equation}
This frequency dependence agrees with the neutral limit of
Ref.~\cite{Faulkner:2009wj}.

At exceptional masses, the ingoing solution should be combined before
taking limits, with local divergences subtracted where necessary.
For $m_{\mathrm F}=0$, the first-order system directly gives
$V_r/J_r=\ii$ and $G_{1/2}^R=-\ii c_F$. In the
alternate-quantization window $0<|m_{\mathrm F}\ell|<1/2$,
the boundary Legendre transform exchanges source and response;
with positive source normalization, the same dimension-labeled
formula applies with $k=1/2-|m_{\mathrm F}\ell|$.

\section{Operator space and spectral construction}
\label{app:chain}

We assume that the thermal traces defining the midpoint inner product
in Eq.~\eqref{eq:midpointinner} exist, or are defined by regulated KMS
correlators. For a Hermitian seed $\mathcal O_s$, with
$s=\mathrm{S},\mathrm{F}$, define
\begin{equation}
 \mathcal N^s_{\beta,k}
 =(\mathcal O_s,\mathcal O_s)_\beta
 =\frac{1}{Z_\beta}\Tr\!\left(
 e^{-\beta H/2}\mathcal O_s^\dagger
 e^{-\beta H/2}\mathcal O_s\right),
 \label{eq:midpointnormapp}
\end{equation}
where $\mathcal O_{\rm S}=\mathcal O$ and
$\mathcal O_{\rm F}=F$. The corresponding normalized Lehmann measure is
\begin{equation}
 \begin{aligned}
 d\mu_{\rm W}(\omega)=
 &\frac{1}{Z_\beta\mathcal N^s_{\beta,k}}
 \sum_{a,b}e^{-\beta(E_a+E_b)/2}
  |(\mathcal O_s)_{ab}|^2\\
 &\times\delta(\omega-E_a+E_b)\,d\omega .
 \end{aligned}
 \label{eq:Lehmann}
\end{equation}
It is normalized and even under $\omega\mapsto-\omega$, by
interchanging $a$ and $b$. This remains true for a Hermitian
fermionic seed: the Liouvillian is the ordinary commutator
$\mathcal L A=[H,A]$, whereas the anticommutator enters the
physical fermionic response. Charged, nonsymmetric channels need not
have an even midpoint measure.

Lanczos orthogonalization of the iterates of $\mathcal L$ is
equivalent to constructing orthonormal polynomials $P_n$ with
respect to $d\mu_{\rm W}$. For an even measure they obey
\begin{equation}
 \begin{gathered}
 \omega P_n(\omega)=b_{n+1}P_{n+1}(\omega)
                   +b_nP_{n-1}(\omega),
 \\ P_0=1,\qquad b_0=0.
 \end{gathered}
 \label{eq:polynomialrecurrence}
\end{equation}
The spectral amplitudes and moments are
\begin{equation}
 \begin{gathered}
 \psi_n(t)=\int_{\mathbb R}P_n(\omega)e^{-i\omega t}
                  d\mu_{\rm W}(\omega),
 \\
 \mu_{2j}=(-1)^j C^{(2j)}(0),\quad
 \mu_{2j+1}=0,
 \end{gathered}
 \label{eq:spectralamplitudes}
\end{equation}
where $C(t)=\int e^{-i\omega t}d\mu_{\rm W}(\omega)$. In particular,
\begin{equation}
 b_1^2=\mu_2,\qquad
 b_2^2=\frac{\mu_4-\mu_2^2}{\mu_2},\qquad
 b_3^2=\frac{\mu_2\mu_6-\mu_4^2}
 {\mu_2(\mu_4-\mu_2^2)}.
 \label{eq:momentbonds}
\end{equation}
These relations are standard for Jacobi operators
\cite{Teschl,Muck:2022xfc}.

For the conformal chain, the exact midpoint measure is
$\rho_k(\omega)d\omega$ of Eq.~\eqref{eq:measurematch}, with
Lanczos coefficients
\begin{equation}
 b_n=\alpha\sqrt{n(n+2k-1)},\qquad \alpha=\pi T.
 \label{eq:exactbondsapp}
\end{equation}
Its exponentially decaying high-frequency tail,
\begin{equation}
 \rho_k(\omega)\sim
 \frac{2^{2k-1}}{\alpha\Gamma(2k)}
 \left|\frac{\omega}{2\alpha}\right|^{2k-1}
 e^{-\pi|\omega|/(2\alpha)},
 \label{eq:rhotail}
\end{equation}
ensures that all spectral moments are finite. The associated orthonormal
polynomials are Meixner--Pollaczek polynomials,
\begin{equation}
 P_n(\omega)=\sqrt{\frac{n!}{(2k)_n}}\,
 \mathsf P_n^{(k)}\!\left(\frac{\omega}{2\alpha};
 \frac{\pi}{2}\right),
 \label{eq:MP}
\end{equation}
which satisfy Eq.~\eqref{eq:polynomialrecurrence} with the bonds
in Eq.~\eqref{eq:exactbonds}. The normalization follows from
\begin{equation}
 \int_{\mathbb R}
 \left|\Gamma\!\left(k+\frac{i\omega}{2\alpha}\right)\right|^2
 d\omega
 =2^{2-2k}\pi\alpha\Gamma(2k).
 \label{eq:gammaintegral}
\end{equation}

The common measure defines a unitary map from the abstract chain to
the cyclic operator space of either probe:
\begin{equation}
 \mathcal V_s|n\rangle
 =P_n(\mathcal L)\widehat{\mathcal O}_s,
 \qquad s\in\{\mathrm S,\mathrm F\},
 \label{eq:cyclicmapconstruction}
\end{equation}
where $\widehat{\mathcal O}_s$ is the normalized seed. Orthonormality
makes $\mathcal V_s$ an isometry, and its image is dense in the
cyclic subspace by construction. The polynomial recurrence intertwines
$\mathcal L$ with the Jacobi operator $K$ on finite linear
combinations of chain states. Since
$\sum_n b_n^{-1}=\infty$, Carleman's criterion ensures essential
self-adjointness of the Jacobi operator on this core. Thus the common
measure fixes the full Lanczos sequence and the unitary cyclic
evolution in both sectors~\cite{Teschl,Muck:2022xfc}.

The exact amplitudes follow from the
$\mathfrak{sl}(2,\mathbb R)$ disentangling identity
\begin{equation}
 \begin{split}
 e^{-i\alpha t(L_++L_-)}
 ={}&e^{-i\tanh(\alpha t)L_+}
 e^{-2\log\cosh(\alpha t)L_0}\\
 &\times e^{-i\tanh(\alpha t)L_-}.
 \end{split}
 \label{eq:disentangle}
\end{equation}
Acting on the lowest-weight state, with
$L_-|0\rangle=0$ and
$L_+^n|0\rangle=\sqrt{n!(2k)_n}|n\rangle$, gives the amplitudes
in Eq.~\eqref{eq:psin}~\cite{Caputa:2021sib}. Fourier transformation yields
the common measure in Eq.~\eqref{eq:measurematch}, without an
asymptotic approximation.

For completeness, the seed resolvent has the closed form
\begin{equation}
 m_k^+(z)=-\frac{i\,2^{2k-1}}{\alpha}
 B_{1/2}\!\left(k-\frac{iz}{2\alpha},
                k+\frac{iz}{2\alpha}\right),
 \label{eq:incompletebetaresolvent}
\end{equation}
where $B_x(a,b)$ is the incomplete beta function. At the BF value
$k=1/2$, this reduces to
\begin{equation}
 m_{1/2}^+(z)=-\frac{i}{2\alpha}
 \left[
 \psi\!\left(\frac{3-iz/\alpha}{4}\right)
 -\psi\!\left(\frac{1-iz/\alpha}{4}\right)
 \right].
 \label{eq:BFresolvent}
\end{equation}
For the common linear chain at $k=1/2$,
$\mu_2=\alpha^2$, $\mu_4=5\alpha^4$, and
$\mu_6=61\alpha^6$, giving $b_n=\alpha n$ for the first
three bonds and, from Eq.~\eqref{eq:exactbonds}, for the full chain.

Finally, at fixed $k$ and $t$, the limit $T\to0$ collapses the
normalized midpoint measure weakly to a delta function at
$\omega=0$, so $C_k(t)\to1$. This limit describes the midpoint
preparation with imaginary-time separation $\beta/2\to\infty$;
it should not be identified with a vacuum correlator at fixed
Euclidean smearing.


\section{Boundary conditions }
\label{app:globalmodes}

The invariant scalar and Dirac mode spaces in AdS$_2$ are
classified in Refs.~\cite{Higuchi:2021fxg,Blanco:2022quy}. We record the boundary
choices and normalization checks needed for the mode maps in
Section~\ref{sec:global}, using the physical modes $u_n$ and $v_n$
defined there. Throughout this appendix, $k>0$ and
$c=\cos\sigma$.

For the scalar, we select the pure $c^k$ branch at both boundaries
and set the coefficient of the independent $c^{1-k}$ branch to
zero. This gives standard quantization for $k>\tfrac12$ and
the positive-weight alternate quantization for $0<k<\tfrac12$.
At the BF point $k=\tfrac12$, the prescription excludes the
$c^{1/2}\log c$ solution. These are the invariant boundary
conditions underlying Eq.~\eqref{eq:scalarmodes}~\cite{Higuchi:2021fxg}.

For the spinor, we use the signed mass $\mu=k-\tfrac12$ and the
Hamiltonian $H_G^{\mathrm F}$ of Eq.~\eqref{eq:globalDiracH},
which generates evolution in the dimensionless global time $\tau$.
The physical modes in Eq.~\eqref{eq:spinormodes} have the
asymptotic behavior
\begin{equation}
\begin{array}{ll}
\sigma\to+\pi/2:&v^{(1)}=O(c^k),\quad v^{(2)}=O(c^{k+1}),\\[2pt]
\sigma\to-\pi/2:&v^{(1)}=O(c^{k+1}),\quad v^{(2)}=O(c^k).
\end{array}
\label{eq:app_Dirac_retained_branch}
\end{equation}
When $0<k<1$, both asymptotic branches are normalizable in the
physical Dirac product. We select the reflecting boundary
conditions~\cite{Blanco:2022quy}
\begin{equation}
\lim_{\sigma\to+\pi/2}c^{k-1}v^{(2)}=0,
\qquad
\lim_{\sigma\to-\pi/2}c^{k-1}v^{(1)}=0.
\label{eq:app_Dirac_boundary_projectors}
\end{equation}
At $k=\tfrac12$, these conditions remove the indicated
$c^{1/2}$ coefficients; requiring the physical components to
vanish alone would leave the boundary choice undetermined.
For $k\ge1$, the complementary branch is not normalizable.
The retained family is standard for $\mu>0$ and alternate for
$-\tfrac12<\mu<0$. Reversing the signed mass can be implemented
by a constant spinor transformation that also transforms the boundary
projectors; switching quantization requires choosing the other
boundary branch.

For two physical spinors $v$ and $w$, the boundary term is
\begin{equation}
\begin{aligned}
&(v,H_G^{\mathrm F}w)_D-(H_G^{\mathrm F}v,w)_D\\
&\qquad=\left[\frac{\ell}{c}
v^\dagger(- i\sigma_2)w\right]_{-\pi/2}^{\pi/2}.
\end{aligned}
\label{eq:app_Dirac_boundary_form}
\end{equation}
For the retained modes, its endpoint contributions are
$O(c^{2k})$ and vanish for every $k>0$. The bulk spinor space
used in the main text is the positive-global-frequency sector
with these reflecting boundary conditions.

\section{Stress tensors, boundary terms, and charge moments}
\label{app:momentum}

In this appendix, we derive the local stress-tensor expressions used
in Sec.~\ref{sec:momentum}. We then show how their integrals give the
AdS$_2$ isometry generators, discuss the scalar boundary term, and
calculate the charge moments and radial means. We use the normalized
scalar and spinor packets of Eqs.~\eqref{eq:scalarpacket} and
\eqref{eq:spinorpacket}, with the inner products and reflecting
boundary conditions specified in Sec.~\ref{sec:global} and
Appendix~\ref{app:globalmodes}. All stress tensors are vacuum
subtracted and evaluated as one-particle matrix elements.

For convenience, define
\begin{equation}
 \begin{gathered}
 C=\cosh(2\alpha t),\qquad S=\sinh(2\alpha t),\qquad
 z=\cos\sigma,\\
 D=1+iS\sin\sigma,\qquad R=|D|^2,\qquad
 h=k+\tfrac12 .
 \end{gathered}
 \label{eq:D:abbreviations}
\end{equation}

\subsection{Scalar and spinor stress tensors}
\label{app:momentum:scalar}
\label{app:momentum:spinor}

\paragraph{Scalar field.}

We use the complex scalar Lagrangian
\begin{equation}
 \mathcal L_{\mathrm S}
 =-\partial_\mu\Phi^*\partial^\mu\Phi
  -m_{\mathrm S}^2|\Phi|^2 .
\end{equation}
The corresponding minimal stress tensor is
\begin{equation}
 T^{\mathrm S}_{\mu\nu}
 =2\operatorname{Re}
   (\partial_\mu\Phi^*\partial_\nu\Phi)
  +g_{\mu\nu}\mathcal L_{\mathrm S}.
 \label{eq:D:scalarstress}
\end{equation}
On the reference slice $\Sigma_0$, the packet derivatives are
\begin{equation}
 \partial_\tau\Phi_t=-\frac{ikC}{D}\Phi_t,\qquad
 \partial_\sigma\Phi_t
 =-\frac{k(\sin\sigma+iS)}{zD}\Phi_t .
 \label{eq:D:scalarderivatives}
\end{equation}
The Klein--Gordon density is
\begin{equation}
 \varrho_{\mathrm S}=\frac{2kC}{R}|\Phi_t|^2 .
\end{equation}
Using the derivatives above, the mixed stress-tensor component
becomes
\begin{equation}
 -zT^{\mathrm S}_{\tau\sigma}
 =-kS\varrho_{\mathrm S}.
\end{equation}
Since
$\varrho_{\mathrm S}\,d\sigma=p_{\mathrm S}(X)\,dX$,
integration gives
\begin{equation}
 P_\rho^{\mathrm S}=-kS,\qquad q_{\mathrm S}(X)=p_{\mathrm S}(X).
\end{equation}

\paragraph{Spinor field.}

We use the orthonormal-frame gamma matrices
\begin{equation}
 \gamma^{\hat 0}=i\sigma_1,\qquad
 \gamma^{\hat 1}=-\sigma_3,\qquad
 \bar\Psi=\Psi^\dagger\sigma_1,
\end{equation}
with $\gamma^\mu=e^\mu{}_{\hat a}\gamma^{\hat a}$.
In these conventions, the symmetrized Dirac Lagrangian and the
on-shell Hilbert--Belinfante stress tensor are
\begin{align}
 \mathcal L_{\mathrm F}
 &=\frac12\bar\Psi\gamma^\mu
   \overleftrightarrow{\nabla}_\mu\Psi
   -m_{\mathrm F}\bar\Psi\Psi,\nonumber\\
 T^{\mathrm F}_{\mu\nu}
 &=-\frac14\left(
   \bar\Psi\gamma_\mu\overleftrightarrow{\nabla}_\nu\Psi
  +\bar\Psi\gamma_\nu\overleftrightarrow{\nabla}_\mu\Psi
  \right).
 \label{eq:D:diracstress}
\end{align}
Here
\begin{equation}
 \bar\Psi\gamma_\mu\overleftrightarrow{\nabla}_\nu\Psi
 =\bar\Psi\gamma_\mu\nabla_\nu\Psi
  -(\nabla_\nu\bar\Psi)\gamma_\mu\Psi .
\end{equation}
The spinor covariant derivatives are
\begin{equation}
 \nabla_\tau=\partial_\tau+\frac12\tan\sigma\,\sigma_2,
 \qquad
 \nabla_\sigma=\partial_\sigma .
\end{equation}
With the signed mass $\mu=m_{\mathrm F}\ell=k-\tfrac12$,
the Dirac equation gives
\begin{equation}
 \sigma_2\partial_\tau\Psi
 =-\left(\partial_\sigma+\frac12\tan\sigma\right)\Psi
  -\mu\sec\sigma\,\sigma_3\Psi .
 \label{eq:D:diracidentity}
\end{equation}
Multiplying by $\Psi^\dagger$ and taking the imaginary part removes
the terms proportional to $\Psi$ and $\sigma_3\Psi$, since their
expectation values are real. The connection terms also cancel in
the symmetrized stress tensor. We obtain
\begin{align}
 T^{\mathrm F}_{\tau\sigma}
 &=-\ell z^{-1}
   \operatorname{Im}(\Psi^\dagger\partial_\sigma\Psi),
 \nonumber\\
 T^{\mathrm F}_{\tau\tau}
 &=-\ell z^{-1}
   \operatorname{Im}(\Psi^\dagger\partial_\tau\Psi).
 \label{eq:D:diraccomponents}
\end{align}

On $\Sigma_0$, both spinor components have the common factor
$D^{-h}$, and their remaining factors have no $\sigma$-dependent
phase. Since
\begin{equation}
 \partial_\sigma\arg D=\frac{Sz}{R},
\end{equation}
the mixed stress-tensor component becomes
\begin{equation}
 -zT^{\mathrm F}_{\tau\sigma}
 =-hS\,\frac{z^2}{R}\,\varrho_{\mathrm F},
 \qquad
 \frac{z^2}{R}=\frac{1}{1+X^2}.
 \label{eq:D:spinorclosed}
\end{equation}
Thus, unlike the scalar, the spinor charge density contains an
additional factor $1/(1+X^2)$ relative to its norm density.
Its integral follows from
\begin{equation}
 \int_{\mathbb R}\frac{p_{\mathrm F}(X)}{1+X^2}\,dX
 =\frac{\mathrm B(\tfrac12,k+1)}
        {\mathrm B(\tfrac12,k)}
 =\frac{k}{h}.
 \label{eq:D:spinorbeta}
\end{equation}
It follows that
\begin{equation}
 P_\rho^{\mathrm F}=-hS\frac{k}{h}=-kS.
\end{equation}
Dividing the local charge density by this total charge gives
the spinor charge profile in Eq.~\eqref{eq:V:chargeprofiles}.

\subsection{The stress-tensor charge and the isometry generator}
\label{app:momentum:noether}

We now show that the integrated stress tensor gives the generator
of the corresponding AdS$_2$ isometry. For a Killing vector $\xi$,
define the bulk charge on a regulated constant-$\tau$ slice by
\begin{equation}
 G_{\xi,\mathrm{bulk}}^s(\epsilon)
 =\int_{\sigma_-}^{\sigma_+}
 \left(\xi^\tau T^s_{\tau\tau}
       +\xi^\sigma T^s_{\tau\sigma}\right)d\sigma,
 \qquad z(\sigma_\pm)=\epsilon .
 \label{eq:D:bulkcharge}
\end{equation}
We use the convention in which the quantum generator is
$i\mathscr L_\xi$. On $\Sigma_0$, this gives $P_\rho=-G_J$.

For the scalar, the Klein--Gordon equation and an integration by
parts give
\begin{align}
 &\operatorname{Re}
   (\Phi,i\mathcal L_\xi\Phi)_{\mathrm{KG},\epsilon}
 =G_{\xi,\mathrm{bulk}}^{\mathrm S}(\epsilon)\nonumber\\
 &\quad-
 \left[
 \operatorname{Re}\left\{
 \Phi^*(\xi^\tau\partial_\sigma\Phi
       +\xi^\sigma\partial_\tau\Phi)
 \right\}\right]_{\sigma_-}^{\sigma_+}.
 \label{eq:D:KGboundaryidentity}
\end{align}
The terms containing derivatives of $\xi$ cancel because $\xi$
is a Killing vector. On $\Sigma_0$, $J^\tau=0$ and $J^\sigma=z$.
The remaining endpoint term is therefore proportional to
$z\Phi^*\partial_\tau\Phi$. On the retained scalar branch
$\Phi=O(z^k)$, it is $O(\epsilon^{2k+1})$ and vanishes for
every $k>0$. Hence
\begin{equation}
 P_\rho^{\mathrm S}
 =(\Phi,-i\mathcal L_J\Phi)_{\mathrm{KG}}.
\end{equation}

For the spinor, the spinorial Lie derivative is
\begin{equation}
 \mathscr L_J\Psi
 =J^\mu\partial_\mu\Psi
  +\frac12\sin\tau\cos\sigma\,\sigma_2\Psi .
 \label{eq:D:spinJ}
\end{equation}
The second term vanishes on $\Sigma_0$. Using
Eq.~\eqref{eq:D:diraccomponents} and the Dirac inner product gives
\begin{equation}
 (\Psi,-i\mathscr L_J\Psi)_D
 =P_\rho^{\mathrm F}
  -\frac{i\ell}{2}
   [\Psi^\dagger\Psi]_{-\pi/2}^{\pi/2}.
 \label{eq:D:spinorNoether}
\end{equation}
The spinor falloffs in Eq.~\eqref{eq:app_Dirac_retained_branch}
make both endpoint values vanish as $z^{2k}$. Thus the spinor
charge also equals the isometry generator without an endpoint
term.

Applying these identities to finite sums of modes gives the
corresponding matrix elements. Using the ladder operators in
Eqs.~\eqref{eq:scalargenerators} and \eqref{eq:spingenerators},
we find
\begin{equation}
 -i\mathscr L_J=\frac{i}{2}(L_+-L_-)
\end{equation}
in both sectors. The unitary maps of
Sec.~\ref{sec:global:intertwiner} then identify the corresponding
self-adjoint generators. These relations hold directly for smooth
modes and coherent packets. For more general states, the charge
integrals and generator expectation values must exist.

\subsection{Scalar boundary term and global energy}
\label{app:momentum:BF}
\label{app:momentum:slices}

The absence of an endpoint term in the reference-slice charge
does not mean that all charges are free of boundary terms.
On a regulated constant-$\tau$ slice, stress-tensor conservation
gives
\begin{equation}
 \partial_\tau G_{\xi,\mathrm{bulk}}^s(\epsilon)
 =\left[
 \xi^\tau T^s_{\tau\sigma}
 +\xi^\sigma T^s_{\sigma\sigma}
 \right]_{\sigma_-}^{\sigma_+}.
 \label{eq:D:fluxbalance}
\end{equation}
Near either endpoint, write the scalar field as
\begin{equation}
 \Phi=z^k B_\eta(\tau)+O(z^{k+2}),
 \qquad \eta=\pm .
\end{equation}
At $k=\tfrac12$, the logarithmic branch is absent, as specified
in Appendix~\ref{app:globalmodes}. The endpoint term in
Eq.~\eqref{eq:D:KGboundaryidentity} gives the scalar boundary
charge
\begin{equation}
 G_{\xi,\partial}^{\mathrm S}(\epsilon)
 =k\epsilon^{2k-1}
  \sum_{\eta=\pm}\xi^\tau_\eta|B_\eta|^2+o(1),
 \label{eq:D:boundarycharge}
\end{equation}
where $\xi^\tau_\eta$ is the boundary value of the time component
of the Killing vector. The full scalar charge is the limit of
\begin{equation}
 G_{\xi,\mathrm{bulk}}^{\mathrm S}
 +G_{\xi,\partial}^{\mathrm S}.
\end{equation}

To see why this boundary term is needed, let $\eta=+1$ denote
the right endpoint and $\eta=-1$ the left endpoint. The Killing
equation gives
\begin{equation}
 \xi^\sigma
 =-\eta z\,\partial_\tau\xi^\tau_\eta+O(z^3).
\end{equation}
The flux through each endpoint is then
\begin{equation}
 -\eta k\epsilon^{2k-1}
 \partial_\tau\left(\xi^\tau_\eta|B_\eta|^2\right)
 +O(\epsilon^{2k+1}).
\end{equation}
The difference between the two endpoint fluxes is canceled by
the time derivative of $G_{\xi,\partial}^{\mathrm S}$. The
completed charge is therefore conserved as the evaluation slice
is varied.

The same boundary term follows from adding the boundary action
\begin{equation}
 I_\partial
 =-\frac{k}{\ell}\sum_{\eta=\pm}
 \int_{z=\epsilon}
 \sqrt{|\gamma_\partial|}\,|\Phi|^2\,d\tau ,
 \label{eq:D:boundaryaction}
\end{equation}
where $\gamma_\partial$ is the induced metric at the cutoff.
For the outward normal $n$,
\begin{equation}
 n\cdot\partial\Phi
 =-\frac{k}{\ell}\Phi+O(z^{k+2}).
\end{equation}
The boundary variation cancels the leading variation of the
bulk action on the chosen scalar branch. The boundary
contribution vanishes for $k>\tfrac12$, can remain finite at
$k=\tfrac12$, and removes the leading divergence for
$0<k<\tfrac12$ when its coefficient is nonzero. The reflecting
spinor falloffs instead give endpoint flux of order $z^{2k}$.
Thus the completed charges are independent of the evaluation
slice at fixed packet parameter $t$.

At the BF bound, the boundary term also clarifies the scalar
energy. Take $\xi=\partial_\tau$ and $k=\tfrac12$. On
$\Sigma_0$, the boundary coefficients satisfy
\begin{equation}
 |B_+|^2=|B_-|^2=\frac{1}{2C},
\end{equation}
while the minimal bulk stress tensor gives
\begin{equation}
 \left.T^{\mathrm S}_{\tau\tau}\right|_{k=1/2}
 =\frac{S^2\cos\sigma}
 {4(1+S^2\sin^2\sigma)^{3/2}}.
 \label{eq:D:BFbulkenergy}
\end{equation}
For the dimensionless energy $\ell E_G^{\mathrm S}$, the bulk and boundary contributions are
\begin{equation}
 E_{\rm bulk}=\frac{S^2}{2C},\qquad
 E_\partial=\frac{1}{2C},\qquad
 \ell\langle E_G^{\mathrm S}\rangle=\frac C2 .
 \label{eq:D:BFenergy}
\end{equation}
At $t=0$, the dimensionless ground-mode energy $1/2$ comes
entirely from the boundary term in this stress-tensor convention. This is a
decomposition of the energy, not a statement that the scalar
norm is localized at the endpoints. For the spinor, the
Dirac stress tensor gives directly
\begin{equation}
 (\Psi,i\partial_\tau\Psi)_D=kC.
\end{equation}
The total scalar and spinor energies therefore agree:
\begin{equation}
 \ell\langle E_G^s\rangle=k+\CK.
\end{equation}
Unlike the global scalar energy, the reference-slice charge
$P_\rho$ has no endpoint contribution, including at the BF
bound.

\subsection{Charge moments and mean radial offset}
\label{app:momentum:moments}

For $a\ge0$, define the charge moment
\begin{equation}
 \langle|X|^a\rangle_{q,s}
 =\int_{\mathbb R}|X|^a q_s(X)\,dX .
\end{equation}
Using the beta-function integral gives
\begin{align}
 \langle|X|^a\rangle_{q,\mathrm S}
 &=\frac{\mathrm B((a+1)/2,k+\tfrac12-a/2)}
        {\mathrm B(\tfrac12,k+\tfrac12)},
 &a&<2k+1,\nonumber\\
 \langle|X|^a\rangle_{q,\mathrm F}
 &=\frac{\mathrm B((a+1)/2,k+1-a/2)}
        {\mathrm B(\tfrac12,k+1)},
 &a&<2k+2.
 \label{eq:D:chargemoments}
\end{align}
At the upper limits, the moments diverge logarithmically; above
them, they diverge as a power. In particular, the spinor second
moment is finite for every $k>0$, while the scalar second moment
is finite only for $k>\tfrac12$. The first absolute moment is
finite for both fields at every $k>0$. Since
\begin{equation}
 0\le\sqrt{1+\frac{X^2}{C^2}}-1\le\frac{|X|}{C},
\end{equation}
both charge-weighted mean radial offsets are therefore finite.

For the spinor, rationalizing the radial expression gives
\begin{equation}
 0\le C^2\left(\sqrt{1+\frac{X^2}{C^2}}-1\right)
 =\frac{X^2}{\sqrt{1+X^2/C^2}+1}
 \le\frac{X^2}{2}.
 \label{eq:D:chargedominance}
\end{equation}
The upper bound is integrable against $q_{\mathrm F}$ for every
$k>0$. Taking $C\to\infty$ therefore gives
\begin{equation}
 \lim_{C\to\infty}
 C^2\frac{\langle r\rangle_{q,\mathrm F}-r_h}{r_h}
 =\frac12\langle X^2\rangle_{q,\mathrm F}
 =\frac{1}{4k}.
 \label{eq:D:chargemeanlimit}
\end{equation}
This proves the spinor asymptotic result in
Eq.~\eqref{eq:V:chargemeanasymptotic} without assuming that
higher moments are finite. The scalar charge profile equals
the scalar norm profile, so its mean radial offset is the
same as the scalar norm-weighted mean derived in
Eq.~\eqref{eq:radialmeanthreshold}.

\clearpage

\bibliographystyle{apsrev4-2}
\bibliography{literature}

\makeatother

\end{document}